\documentclass[11pt,a4paper]{article}
\usepackage{authblk}
\usepackage[T1]{fontenc}
\usepackage{amsmath,amssymb,amsthm}
\usepackage{geometry}
\usepackage{enumitem}
\usepackage{xcolor}
\usepackage{hyperref}

\numberwithin{equation}{section}

\newtheoremstyle{plainbr}{\topsep}{\topsep}{\itshape}{}{\bfseries}{.}{\newline}{}
\newtheoremstyle{definitionbr}{\topsep}{\topsep}{\normalfont}{}{\bfseries}{.}{\newline}{}
\newtheoremstyle{remarkbr}{\topsep}{\topsep}{\normalfont}{}{\itshape}{.}{\newline}{}

\theoremstyle{plainbr}
\newtheorem{theorem}{Theorem}[section]
\newtheorem{proposition}[theorem]{Proposition}
\newtheorem{lemma}[theorem]{Lemma}
\newtheorem{corollary}[theorem]{Corollary}
\theoremstyle{definitionbr}
\newtheorem{definition}[theorem]{Definition}
\theoremstyle{remarkbr}
\newtheorem{remark}[theorem]{Remark}

\newcommand{\Spine}{\mathrm{Spin}^{e}_{1,3}}

\newcommand{\SpineH}{\mathrm{Spin}^{e}_{H}}
\newcommand{\SOeH}{\mathrm{SO}^{e}_{H}}
\newcommand{\Cl}{\mathcal{C}\ell}
\newcommand{\End}{\operatorname{End}}
\newcommand{\HV}{H_V}
\newcommand{\HM}{H(M)}
\newcommand{\Dring}{\mathring D}
\newcommand{\gring}{{\mathring g}}
\newcommand{\wtens}{\,\widehat{\otimes}\,}
\newcommand{\RH}{\mathbb R^{H}}
\newcommand{\CRH}{\mathbb C\otimes\mathbb R^{H}}
\newcommand{\fH}{f_{H}}

\newcommand{\IH}{I_H(M)}
\newcommand{\IcH}{I_{c,H}(M)}
\newcommand{\Pcan}{P^{\,\mathrm{can}}_{\SpineH}(M)}
\newcommand{\Ext}{{\textstyle\bigwedge}}
\newcommand{\dslash}{\partial\!\!\!/}
\newcommand{\DiracH}{\partial\!\!\!/_{H}}
\newcommand{\dcon}{\boldsymbol{\partial}}
\newcommand{\Diamondop}{\lozenge}
\newcommand{\PartI}[1]{\cite[#1]{PartI}}

\begin{document}

\title{\textbf{The Dirac Operator on the Hyperbolic Clifford Algebra} \\ Part II}

\author{E. Notte-Cuello}
\affil{Departamento de Matem\'aticas, Universidad de La Serena, Av. J. Cisternas 1200, Chile}

\author{J. M. Hoff da Silva}
\affil{Departamento de F\'isica, Universidade Estadual Paulista, UNESP, Av. Dr. Ariberto Pereira da Cunha, 333, Guaratinguet\'a, SP, Brazil}

\date{}

\maketitle

\begin{abstract}
\noindent In this work we define and study Dirac operators on the hyperbolic Clifford algebra $\RH=\Cl(\HV)$, the ``mother algebra'' of the hyperbolic space $\HV=V\oplus V^*$, in three stages of increasing generality. First, the \emph{standard hyperbolic Dirac operator} $\DiracH=\dslash_H^{+}+\dslash_H^{-}$ on the hyperbolic Clifford bundle $\Cl(\HM)$, whose two halves are Dirac-type operators for $\gring$ and $-\gring$ obtained from the isotropic extension of the Levi-Civita connection. Second, its generalization $\dcon_H$ to an arbitrary linear connection with torsion and non-metricity. Third, the \emph{spinorial Dirac operator} $\partial^s_H$ on the hyperbolic spin-Clifford bundle, defined through the anchor of $TM\oplus T^*M$, for which we compute the square, the decomposition into two Dirac-type operators, the Hodge--de Rham realization on the canonical ideal spinor bundle and the Dirac--Hestenes form. Finally we analyse the corresponding Dirac equation: we prove its covariance, a no-go result for massive solutions with the anchor operator, and its reduction to the Dirac--K\"ahler equation when the positive half of the operator is used.
\end{abstract}



\section{Introduction}

The Dirac operator, introduced in 1928 to factorize the Klein--Gordon operator, is the canonical example of a first-order elliptic operator on a spin Riemannian manifold and it is the starting point of some of the deepest constructions of differential geometry and topology, such as the Atiyah--Singer index theorem. In the formalism of Clifford bundles it is the natural language for Maxwell's and Dirac's equations, and it allows Einstein's equations to be written in a Maxwell-like form \cite{RodriguesCapelas2016}. In that formalism the Dirac operator depends both on the connection and on the bundle on which it acts. There is the standard Dirac operator $\dslash=\theta^\alpha\Dring_{e_\alpha}=d-\delta$, associated with the Levi-Civita connection $\Dring$ of a metric $\gring$ and acting on the Clifford bundle of differential forms $\Cl(M,\gring)$. There is its generalization $\dcon=\theta^\alpha\nabla_{e_\alpha}$ for an arbitrary linear connection on a Riemann--Cartan--Weyl space $(M,\gring,\nabla)$, related to $\dslash$ through the torsion and non-metricity of $\nabla$ \cite{RodriguesCapelas2016,NotteCuelloRodriguesSouza2007}. Finally, the spin-Dirac operator acts on sections of the spin-Clifford bundles and gives an equation for spinor fields, the $DEC\ell^l$, which is equivalent to the Dirac--Hestenes equation although of a very different mathematical nature \cite{MosnaRodrigues2004,Rodrigues2004}.

The hyperbolic Clifford algebra $\RH=\Cl(\HV)$ of $\HV=V\oplus V^*$ is endowed with the neutral form induced by the duality pairing. It was introduced by Doran, Hestenes, Sommen and Van Acker \cite{DoranHestenesSommenVanAcker1993} as the geometric algebra $\mathcal R_{n,n}$ generated by an $n$-dimensional vector space and its dual. They called it the \emph{mother algebra} and proposed it as a common setting for the Grassmann and the Clifford algebras. In their construction, $V$ and $V^*$ are spanned by a Witt basis of null vectors. The associated orthonormal basis splits $\mathbb R^{n,n}$ into orthogonal subspaces of complementary signature. They showed that $\mathcal R_{n,n}$ is isomorphic to the endomorphism algebra of the Euclidean geometric algebra $\mathcal R_n$. They also showed that a product of commuting idempotents, the ``mother idempotent'', generates a minimal left ideal on which the null vectors act as exterior and interior multiplications. Finally, they identified $\mathrm{GL}(n,\mathbb R)$ with the stability group of a bivector in $\mathrm{Spin}(n,n)$, so that every Lie group can be represented as a spin group. Da Rocha and Vaz \cite{daRochaVaz2006} later considered $V$ together with a chiral copy of $V$, defined through Rota's bracket. With the pairing as metric, both copies are maximal totally isotropic subspaces of their direct sum. They introduced the corresponding Witt and orthonormal bases of signature $(n,n)$ and a hyperbolic Clifford algebra over this direct sum, viewed as $\mathbb D\otimes V$ with $\mathbb D$ the hyperbolic numbers. In this setting $\Cl_{p,q}$ embeds into $\Cl_{p+1,q+1}$, which is its extended Clifford algebra. Rodrigues and de Souza \cite{RodriguesSouza2007} studied $\RH$ as the algebra of multivecfors. It is isomorphic to $\Cl(V,b)\wtens\Cl(V,-b)$ for every non-degenerate symmetric form $b$ on $V$, and hence contains both the multivector and the multiform algebras. This is a further reason for the name mother algebra. The associated bundle theory was started in \cite{NotteCuello2026} and completed in Part~I of the present work \cite{PartI}, where we constructed the canonical primitive idempotent $\fH$, the canonical hyperbolic spin structure, the hyperbolic spinor and spin-Clifford bundles with their ideal subbundles, and the hyperbolic spin connection induced by the isotropic extension $\nabla^H$ of an arbitrary linear connection $\nabla$ on $M$. Up to normalization, $\fH$ is the mother idempotent of \cite{DoranHestenesSommenVanAcker1993}, with the roles of $V$ and $V^*$ exchanged. The action of $V^*$ and $V$ on its left ideal is the exterior and interior multiplication of \cite{DoranHestenesSommenVanAcker1993}.

The purpose of this Part~II is to define the Dirac operators on the hyperbolic Clifford algebra, following the order in which the classical operators are introduced in \cite{RodriguesCapelas2016,MosnaRodrigues2004} and to establish their main properties. The guiding idea is that a metric $\gring$ on $M$ splits $\HM=TM\oplus T^*M$ orthogonally into two subbundles $H_\pm$ with $\Cl(H_\pm)\simeq\Cl(TM,\pm\gring)$, which is the bundle version of the mother-algebra isomorphism and of the splitting of $\mathbb R^{n,n}$ into subspaces of complementary signature \cite{DoranHestenesSommenVanAcker1993}. Each Dirac operator of the theory is therefore the sum of two Dirac-type operators, one for $\gring$ and one for $-\gring$, but their sum turns out to be independent of the splitting and determined by the canonical tensor $\sum_k\theta^k\otimes e_k$ alone.

For the standard hyperbolic Dirac operator $\DiracH=\dslash_H^{+}+\dslash_H^{-}$ on the hyperbolic Clifford bundle $\Cl(\HM)$, we show that $\DiracH$ does not depend on the metric splitting, that $\Cl(\HM)\simeq\Ext T^*M\otimes\Ext TM$ intertwines $\DiracH$ with twice the exterior covariant derivative, so that $\DiracH^{\,2}$ is a zeroth-order curvature operator, and that on the canonical ideal $\Cl(\HM)\fH\simeq\Ext T^*M$ the two halves reduce to $d-\delta$ and $d+\delta$. We also establish a hyperbolic Poincar\'e duality.

For its generalization $\dcon_H$ to an arbitrary linear connection $\nabla$ with torsion and non-metricity, the distortion of $\nabla$ splits into a part acting separately on each factor $\Cl(TM,\pm\gring)$ of the mother algebra and a part, determined by the non-metricity, which mixes them. The non-metricity cancels in $\dcon_H$ and the hyperbolic Poincar\'e duality holds without corrections for every linear connection.

For the spinorial Dirac operator $\partial^s_H$ on the hyperbolic spin-Clifford bundle, defined through the anchor of $TM\oplus T^*M$, we show that $\partial^s_H=\tfrac1{\sqrt2}(\partial^s_{\gring}+\partial^s_{-\gring})$, that its square is the trace of the curvature (zero for Levi-Civita), and that on the canonical ideal spinor bundle it realizes $\sqrt2\,d$, while its halves realize $d\mp\delta$. The associated Dirac equation has no massive solutions for torsion-free connections, but with the positive half it becomes the Dirac--K\"ahler equation.

The paper is organized as follows. Section~\ref{sec:prelim} summarizes the results of Part~I that are used below, recalls the classical Dirac operators on $\Cl(M,\gring)$ and describes the metric splitting $\HM=H_+\oplus H_-$. Section~\ref{sec:standard} defines the standard hyperbolic Dirac operator $\DiracH=\dslash_H^++\dslash_H^-$ on $\Cl(\HM)$ and establishes its intrinsic form, its principal symbol, its realization through $\Cl(\HM)\simeq\Ext T^*M\otimes\Ext TM$ and on the canonical ideal, the structure of its square, and a hyperbolic Poincar\'e duality. Section~\ref{sec:RCW} generalizes these results to an arbitrary linear connection with torsion and non-metricity. Section~\ref{sec:spin} defines the spinorial Dirac operator $\partial^s_H$ on the hyperbolic spin-Clifford bundle and studies its square, its decomposition, its Hodge--de Rham realization and its relation with $\DiracH$. Section~\ref{sec:equation} analyses the corresponding Dirac equation, and Section~\ref{sec:conclusions} contains the conclusions.

\section{Preliminaries}\label{sec:prelim}

Throughout, $M$ is an oriented manifold of dimension $n\geq3$, $V$ is a real vector space of dimension $n$ (the case of physical interest being $V=\mathbb R^{1,3}$) and we use the notation and conventions of Part~I \cite{PartI}. Vector fields on $M$ are denoted by $Z,Z_1,Z_2$, sections of $TM$ and $T^*M$ by $Y_*,W_*$ and $Y^*,W^*$, and sections of $\HM=TM\oplus T^*M$ by $\mathbf Y=Y_*\oplus Y^*$. We begin by summarizing the results of Part~I that are used below.

\noindent\textbf{The algebra.} $\HV=(V\oplus V^*,\langle\,,\,\rangle)$, $\langle x_*\oplus x^*,y_*\oplus y^*\rangle=x^*(y_*)+y^*(x_*)$, is neutral of signature $(n,n)$, and $V$, $V^*$ are maximal totally isotropic. For a basis $\{e_k\}$ of $V$ with dual basis $\{\theta^k\}$, the Witt basis $\{e_k,\theta^k\}$ and the orthonormal basis
\begin{equation}\label{eq:orthonormal}
\sigma_k=\tfrac{1}{\sqrt2}(e_k\oplus\theta^k),\qquad \sigma_{n+k}=\tfrac{1}{\sqrt2}(-e_k\oplus\theta^k),\qquad e_k=\tfrac1{\sqrt2}(\sigma_k-\sigma_{n+k}),\quad \theta^k=\tfrac1{\sqrt2}(\sigma_k+\sigma_{n+k}),
\end{equation}
satisfy $\langle\sigma_k,\sigma_l\rangle=\delta_{kl}$, $\langle\sigma_{n+k},\sigma_{n+l}\rangle=-\delta_{kl}$, $\langle\sigma_k,\sigma_{n+l}\rangle=0$ \PartI{Eqs.~(2.2)--(2.3)}. In $\RH=\Cl(\HV)\simeq M_{2^n}(\mathbb R)$ \PartI{Proposition~2.2},
\begin{equation}\label{eq:witt}
e_ke_l=-e_le_k,\qquad \theta^k\theta^l=-\theta^l\theta^k,\qquad e_k\theta^l+\theta^le_k=2\delta_k^l,
\end{equation}
so that $\Ext V$ and $\Ext V^*$ are subalgebras on which the Clifford product is the exterior product. For $A\in\mathrm{GL}(V)$, $j(A)=A\oplus(A^{-1})^*$ is an isometry of $\HV$, with differential $j_*(a)=a\oplus(-a^*)$ \PartI{Eq.~(2.4)}. Under the Chevalley identification $\RH\simeq\Ext\HV$, every $u\in\RH$ has a grade decomposition, and for $\mathbf y\in\HV$, $\mathbf yu=\mathbf y\lrcorner u+\mathbf y\wedge u$, with $\lrcorner$ the left contraction induced by $\langle\,,\,\rangle$. The volume element $\varpi=\sigma_1\cdots\sigma_{2n}$ satisfies $\varpi^2=1$ and $\varpi u=\hat u\varpi$ \PartI{Proposition~3.4}. By Rodrigues and de Souza \cite{RodriguesSouza2007} (see \PartI{Proposition~2.1}), for every non-degenerate symmetric bilinear form $b$ on $V$,
\begin{equation}\label{eq:tensor-iso}
\Cl(\HV)\simeq\Cl(V,b)\wtens\Cl(V,-b),\qquad x_*\oplus x^*\mapsto x_+\wtens1+1\wtens x_-,\quad x_\pm=\tfrac1{\sqrt2}(b^*x^*\pm x_*).
\end{equation}

\noindent\textbf{Algebraic spinors.} The element $\fH=\prod_k\tfrac12e_k\theta^k=\prod_k\tfrac12(1+\sigma_k\sigma_{n+k})$ is a real primitive idempotent of $\RH$ and of $\CRH$, invariant under $j(\mathrm{GL}(V))$ \PartI{Theorem~3.1}. It satisfies $e_k\fH=0=\fH\theta^k$, $\fH\RH\fH=\mathbb R\fH$, and
\begin{equation}\label{eq:fock}
\RH\fH=\RH\theta^*=\{\alpha\fH:\alpha\in\Ext V^*\},\qquad \theta^k(\alpha\fH)=(\theta^k\wedge\alpha)\fH,\qquad e_k(\alpha\fH)=2(i_{e_k}\alpha)\fH,
\end{equation}
while $\fH\RH=\{\fH\lambda:\lambda\in\Ext V\}$. We write $s(\alpha)=2^{-r/2}\alpha$ for $\alpha\in\Ext^rV^*$ (or $\Ext^rV$); then \eqref{eq:fock} becomes
\begin{equation}\label{eq:fock-s}
\theta^k\,s(\alpha)\fH=\sqrt2\,s(\theta^k\wedge\alpha)\fH,\qquad e_k\,s(\alpha)\fH=\sqrt2\,s(i_{e_k}\alpha)\fH .
\end{equation}

\noindent\textbf{Groups.} The Lie algebra of $\SpineH$ is $\Ext^2\HV$, and $d\rho:X\mapsto[X,\cdot\,]|_{\HV}$ is an isomorphism onto $\mathfrak{so}(\HV)$ with inverse $\Omega\mapsto X_\Omega=\tfrac14\Omega_{AB}E^A\wedge E^B$; for $\Omega=j_*(a)$, $ae_l=a^k{}_le_k$, one has $X_\Omega=\tfrac12a^k{}_le_k\wedge\theta^l$, and $[X_\Omega,\cdot\,]$ is the derivation of $\RH$ extending $\Omega$ \PartI{Lemma~4.3}. Moreover $j|_{\mathrm{GL}^+(V)}$ has a canonical lift $\tilde\jmath:\mathrm{GL}^+(V)\to\SpineH$ \PartI{Proposition~4.4}.

\noindent\textbf{Bundles.} The hyperbolic Clifford bundle is $\Cl(\HM)=P_{\SOeH}(M)\times_\rho\RH$, with $P_{\SOeH}(M)=F^+(M)\times_j\SOeH$ generated by the \emph{Witt-induced} orthonormal frames $\sigma_k=\tfrac1{\sqrt2}(e_k\oplus\theta^k)$, $\sigma_{n+k}=\tfrac1{\sqrt2}(-e_k\oplus\theta^k)$ of positively oriented frames $\{e_k\}$ of $TM$ \PartI{\S5}. The elements $\fH$ and $\varpi$ define global sections of $\Cl(\HM)$, the \emph{canonical idempotent} and the \emph{volume element}. Every oriented $M$ carries the canonical hyperbolic spin structure $\Pcan=F^+(M)\times_{\tilde\jmath}\SpineH$ \PartI{Theorem~5.2}, and we fix a hyperbolic spin structure $(P_{\SpineH}(M),\Upsilon)$. Over it we have the spin-Clifford bundles $\Cl^{l}_{\SpineH}(M)=P_{\SpineH}(M)\times_l\RH$ and $\Cl^{r}_{\SpineH}(M)=P_{\SpineH}(M)\times_r\RH$, their complexifications, the spinor bundles $S_H(M)$, $S_{c,H}(M)$ \PartI{Definitions~6.1--6.5}, and $\Cl(\HM)\simeq P_{\SpineH}(M)\times_{\mathrm{Ad}}\RH$ \PartI{Proposition~6.6}. For a local section $\zeta$ of $P_{\SpineH}(M)$, sections are written $[\zeta,\psi_\zeta]$, and $\Xi_\zeta=[\zeta,1]$ is an invertible local section of $\Cl^l_{\SpineH}(M)$. $\Cl^l_{\SpineH}(M)$ is a left module bundle over $\Cl(\HM)$ \PartI{Proposition~6.7}, so that locally every $\Psi$ is $\Psi=\psi\,\Xi_\zeta$ with $\psi\in\sec\Cl(H(U))$ \PartI{Corollary~6.8}. For a primitive idempotent $f$, $I_f(M)=\{\Psi\in\Cl^l_{\SpineH}(M):\Psi f=\Psi\}$; the canonical real and complex ideal spinor bundles are $\IH=I_{\fH}(M)$ and $\IcH$ \PartI{Definition~6.10, Theorem~6.12}, and for $\Pcan$ the Fock map
\begin{equation}\label{eq:Fock-map}
\Phi:\Ext T^*M\otimes(\Ext^nTM)^{1/2}\to\IH,\qquad \Phi\big(\alpha\otimes(e_*)^{1/2}\big)=\big[[e,1],s(e^*\alpha)\fH\big],
\end{equation}
is an isomorphism, under which $Y^*\in T^*M$ and $Y_*\in TM$ act as $\sqrt2\,Y^*\wedge$ and $\sqrt2\,i_{Y_*}$ \PartI{Theorem~6.13}; in the presence of a metric of any signature, $\IH\simeq\Ext T^*M$.

\noindent\textbf{Connections.} For a linear connection $\nabla$ on $TM$ (arbitrary: neither metric nor torsion-free), the \emph{isotropic extension} $\nabla^H_Z(Y_*\oplus Y^*)=(\nabla_ZY_*)\oplus(\nabla_ZY^*)$ is compatible with $\langle\,,\,\rangle$ and extends uniquely to a connection on $\Cl(\HM)$ that is a derivation of the Clifford product \PartI{Definition~7.1, Lemma~7.2}. If $\nabla_Ze_l=\omega_l{}^k(Z)e_k$, then $\nabla_Z\theta^k=-\omega_l{}^k(Z)\theta^l$ and the connection matrix of $\nabla^H$ in the Witt-induced frame is $j_*(\omega(Z))$. On the subalgebras $\Ext TM$, $\Ext T^*M$, $\nabla^H$ is the connection induced by $\nabla$; the sections $\fH$ and $\varpi$ are $\nabla^H$-parallel \emph{for every linear connection} \PartI{Proposition~7.4}. The hyperbolic spin connection $\nabla^s_Z[\zeta,\psi_\zeta]=[\zeta,Z(\psi_\zeta)+\tfrac12\omega^\zeta_Z\psi_\zeta]$, with $\omega^\zeta_Z=2X_{\Omega^\zeta(Z)}$, is well defined on $\Cl^l_{\SpineH}(M)$, $S_H(M)$ and $S_{c,H}(M)$; it satisfies $\nabla^s_Z(\phi\Psi)=(\nabla^H_Z\phi)\Psi+\phi\nabla^s_Z\Psi$, commutes with right multiplication by constants (hence preserves every $I_f(M)$), has curvature $R^s(Z_1,Z_2)=\tfrac12\underline\Omega(Z_1,Z_2)$, and in a Witt-induced frame $\omega^\zeta_Z=\omega_l{}^k(Z)e_k\wedge\theta^l$ and $\underline\Omega(Z_1,Z_2)=R^k{}_l(Z_1,Z_2)\,e_k\wedge\theta^l$ \PartI{Definition~7.6, Theorems~7.7--7.8, Proposition~7.9}. On $\IH$ and for $\Pcan$, $\nabla^s=\nabla\otimes1+1\otimes\nabla^{(1/2)}$ under \eqref{eq:Fock-map}, which reduces to the connection induced on forms when $\nabla$ is compatible with a metric \PartI{Proposition~7.9}.

\subsection{Classical Dirac operators on $\Cl(M,\gring)$}\label{sec:classical}

We recall from \cite{RodriguesCapelas2016} the results on the Clifford bundle of differential forms $\Cl(M,\gring)$ that will be used. Let $\gring$ be a metric of arbitrary signature on $M$, $\{e_\alpha\}$ a local frame of $TM$ and $\{\theta^\alpha\}$ its dual coframe. For a $1$-form $\xi$ and $A\in\sec\Cl(M,\gring)$, the Clifford product is $\xi A=\xi\lrcorner A+\xi\wedge A$, with $\xi\lrcorner A=i_{\gring^\sharp\xi}A$.

\begin{definition}[{\cite[Definition~275]{RodriguesCapelas2016}}]\label{def:275}
The \emph{standard Dirac operator} on $\Cl(M,\gring)$ is $\dslash=\theta^\alpha\Dring_{e_\alpha}$, where $\Dring$ is the Levi-Civita connection of $\gring$. One writes $\dslash A=\dslash\lrcorner A+\dslash\wedge A$, with $\dslash\lrcorner A=\theta^\alpha\lrcorner\Dring_{e_\alpha}A$ and $\dslash\wedge A=\theta^\alpha\wedge\Dring_{e_\alpha}A$.
\end{definition}

\begin{proposition}[{\cite[Proposition~278 and Eq.~(4.93)]{RodriguesCapelas2016}}]\label{prop:278}
$\dslash\wedge=d$, $\dslash\lrcorner=-\delta$, so that $\dslash=d-\delta$, where $\delta$ is the Hodge codifferential of $\gring$; and $\dslash^{\,2}=\Diamondop:=-(d\delta+\delta d)$, the Hodge Laplacian.
\end{proposition}

\begin{definition}[{\cite[Definition~284]{RodriguesCapelas2016}}]\label{def:284}
For an arbitrary linear connection $\nabla$ on $M$, the \emph{Dirac operator} associated with $\nabla$ is $\dcon=\theta^\alpha\nabla_{e_\alpha}$ acting on sections of $\Cl(M,\gring)$, with $\dcon\wedge A=\theta^\alpha\wedge\nabla_{e_\alpha}A$ and $\dcon\lrcorner A=\theta^\alpha\lrcorner\nabla_{e_\alpha}A$.
\end{definition}

Let $\Theta^\rho$ and $\mathbf Q^\rho$ be the torsion and non-metricity $2$-forms of $\nabla$ (with $\mathbf Q_{\mu\alpha\beta}=-\nabla_\mu\gring_{\alpha\beta}$), and write $i_\rho A=\theta_\rho\lrcorner A$, $j_\rho A=\theta_\rho\wedge A$, as in \cite{RodriguesCapelas2016}.

\begin{proposition}[{\cite[Propositions~285 and 287]{RodriguesCapelas2016}}]\label{prop:287}
For homogeneous multiforms $A$ of degree $r$,
\begin{align}
\dcon\wedge&=\dslash\wedge-\Theta^\rho\wedge i_\rho,\qquad \dcon\lrcorner=\dslash\lrcorner-(\Theta-\mathbf Q)^\rho\lrcorner j_\rho,\label{eq:287}\\
(-1)^r\star^{-1}\dcon\lrcorner\star&=\dcon\wedge+\mathbf Q^\rho\wedge i_\rho,\qquad (-1)^{r+1}\star^{-1}\dcon\wedge\star=\dcon\lrcorner-\mathbf Q^\rho\lrcorner j_\rho,\label{eq:285}
\end{align}
where $\star$ is the Hodge star of $\gring$.
\end{proposition}

Note that $\dcon\wedge=\theta^\alpha\wedge\nabla_{e_\alpha}$ does not involve the metric at all, while $\dcon\lrcorner$ does. Replacing $\gring$ by $-\gring$ (with the same connection) leaves $\dcon\wedge$ unchanged and changes the sign of every contraction, so that the Dirac operator of $\nabla$ on $\Cl(M,-\gring)$ is
\begin{equation}\label{eq:minus-g}
\dcon_{-\gring}=\dcon\wedge-\dcon\lrcorner,\qquad\text{and for }\nabla=\Dring:\qquad \dslash_{-\gring}=d+\delta,\quad \dslash_{-\gring}^{\,2}=d\delta+\delta d=-\Diamondop ,
\end{equation}
where here and below $\lrcorner$, $\delta$ and $\Diamondop$ always refer to $\gring$ (in particular $\delta_{-\gring}=-\delta$).

\subsection{The metric splitting of $\HM$}\label{sec:splitting}

A metric $\gring$ on $M$, of any signature, gives the bundle version of the mother-algebra isomorphism \eqref{eq:tensor-iso}. Following \PartI{Remark~7.3}, put
\begin{equation}\label{eq:Hpm}
H_\pm:=\{Y_*\oplus\pm\gring^\flat Y_*:\ Y_*\in TM\},\qquad \gamma_+(Y_*):=\tfrac1{\sqrt2}\big(Y_*\oplus\gring^\flat Y_*\big),\qquad \gamma_-(Y_*):=\tfrac1{\sqrt2}\big(-Y_*\oplus\gring^\flat Y_*\big)
\end{equation}
and, for $\xi\in T^*M$, $\xi_\pm:=\gamma_\pm(\gring^\sharp\xi)=\tfrac1{\sqrt2}(\pm\gring^\sharp\xi\oplus\xi)$.

\begin{lemma}\label{lem:splitting}\leavevmode\vspace*{-\baselineskip}
\begin{enumerate}[label=(\alph*),topsep=0pt]
\item $\HM=H_+\oplus H_-$ orthogonally, $\gamma_\pm:TM\to H_\pm$ are isomorphisms with $\langle\gamma_\pm(Y_*),\gamma_\pm(W_*)\rangle=\pm\gring(Y_*,W_*)$, and they induce isomorphisms of algebra bundles $\Cl(TM,\pm\gring)\simeq\Cl(H_\pm)\subset\Cl(\HM)$, whose images supercommute. Fibrewise this is \eqref{eq:tensor-iso} with $b=\gring$.
\item $\xi_\pm^2=\pm\gring^{-1}(\xi,\xi)$, $\xi_+\xi_-+\xi_-\xi_+=0$, and $\xi_++\xi_-=\sqrt2\,\xi$.
\item For $a\in\End(T_xM)$, $j_*(a)$ preserves $H_\pm$ if and only if $a$ is $\gring$-skew, in which case $j_*(a)\gamma_\pm=\gamma_\pm a$; and $j_*(a)$ maps $H_\pm$ into $H_\mp$ if and only if $a$ is $\gring$-symmetric. Consequently, for skew $a$, $X_{j_*(a)}\in\Ext^2H_+\oplus\Ext^2H_-$, and for symmetric $a$, $X_{j_*(a)}\in H_+\wedge H_-$.
\item If $\nabla$ is a linear connection with $\nabla\gring=0$, then $H_\pm$ are $\nabla^H$-parallel and $\nabla^H\gamma_\pm=\gamma_\pm\nabla$.
\end{enumerate}
\end{lemma}
\begin{proof}
(a) $\langle Y_*\oplus\epsilon\gring^\flat Y_*,W_*\oplus\epsilon'\gring^\flat W_*\rangle=(\epsilon+\epsilon')\gring(Y_*,W_*)$, which vanishes for $\epsilon=-\epsilon'$ and equals $\pm2\gring$ for $\epsilon=\epsilon'=\pm1$; with the factor $\tfrac12$ from the normalization and the sign of $Y_*$ in $\gamma_-$ (irrelevant for the form), $\langle\gamma_\pm Y_*,\gamma_\pm W_*\rangle=\pm\gring(Y_*,W_*)$. By the universal property, $\gamma_\pm$ extend to injective algebra homomorphisms $\Cl(TM,\pm\gring)\to\Cl(\HM)$, and elements of $H_+$ anticommute with elements of $H_-$ by orthogonality. For $x=x_*\oplus x^*$ one checks $x=\gamma_+(x_+)+\gamma_-(x_-)$ with $x_\pm=\tfrac1{\sqrt2}(\gring^\sharp x^*\pm x_*)$, which is the Clifford map of \eqref{eq:tensor-iso}.

(b) In $\Cl(\HM)$ every $\mathbf v\in\HM$ satisfies $\mathbf v^2=\langle\mathbf v,\mathbf v\rangle$ and by polarization $\mathbf u\mathbf v+\mathbf v\mathbf u=2\langle\mathbf u,\mathbf v\rangle$. Since $\xi_\pm=\gamma_\pm(\gring^\sharp\xi)$, part (a) gives $\xi_\pm^2=\pm\gring(\gring^\sharp\xi,\gring^\sharp\xi)=\pm\xi(\gring^\sharp\xi)=\pm\gring^{-1}(\xi,\xi)$. As $\xi_+\in H_+$, $\xi_-\in H_-$ and $H_+\perp H_-$, we get $\xi_+\xi_-+\xi_-\xi_+=2\langle\xi_+,\xi_-\rangle=0$. Finally, $\xi_++\xi_-=\tfrac1{\sqrt2}\big((\gring^\sharp\xi-\gring^\sharp\xi)\oplus2\xi\big)=\sqrt2\,\xi$.

(c) $j_*(a)(Y_*\oplus\pm\gring^\flat Y_*)=aY_*\oplus\mp a^*\gring^\flat Y_*$. If $a$ is skew, $a^*\gring^\flat=-\gring^\flat a$ and the result is $aY_*\oplus\pm\gring^\flat(aY_*)\in H_\pm$; if $a$ is symmetric, $a^*\gring^\flat=\gring^\flat a$ and the result lies in $H_\mp$; since every $a$ is uniquely the sum of a skew and a symmetric part, the converses follow. The last statement follows from $[\mathbf a\wedge\mathbf b,\mathbf v]=2(\langle\mathbf b,\mathbf v\rangle\mathbf a-\langle\mathbf a,\mathbf v\rangle\mathbf b)$: bivectors in $\Ext^2H_\pm$ preserve $H_+$ and $H_-$, while bivectors in $H_+\wedge H_-$ exchange them, and $\Ext^2\HM=\Ext^2H_+\oplus(H_+\wedge H_-)\oplus\Ext^2H_-$.

(d) This is \PartI{Remark~7.3}. For every $W_*$, $(\nabla_Z(\gring^\flat Y_*))(W_*)=Z\gring(Y_*,W_*)-\gring(Y_*,\nabla_ZW_*)=\gring(\nabla_ZY_*,W_*)+(\nabla_Z\gring)(Y_*,W_*)$, so $\nabla\gring=0$ gives $\nabla_Z(\gring^\flat Y_*)=\gring^\flat(\nabla_ZY_*)$. Hence $\nabla^H_Z(Y_*\oplus\pm\gring^\flat Y_*)=\nabla_ZY_*\oplus\pm\gring^\flat(\nabla_ZY_*)\in\sec H_\pm$, i.e.\ $H_\pm$ are $\nabla^H$-parallel, and by linearity $\nabla^H_Z\gamma_\pm(Y_*)=\tfrac1{\sqrt2}\big(\pm\nabla_ZY_*\oplus\gring^\flat\nabla_ZY_*\big)=\gamma_\pm(\nabla_ZY_*)$. Since $\nabla^H$ is a derivation of the Clifford product, it also preserves the subalgebra bundles $\Cl(H_\pm)$.
\end{proof}

\begin{remark}\label{rem:reading}
Formula \eqref{eq:tensor-iso} suggests defining a hyperbolic Dirac operator as ``$\dslash_\gring\wtens1+1\wtens\dslash_{-\gring}$''. Taken literally, a tensor product of two differential operators is not an operator on sections, since $(\dslash A)\otimes B$ is not $C^\infty(M)$-balanced. The correct reading, adopted in Definition~\ref{def:DH} below, is that $\dslash_\gring\wtens1$ is Clifford multiplication by the images $\gamma_+(\cdot)$ of the generators of the first factor, composed with a single covariant derivative $\Dring^H$ acting on the whole algebra $\Cl(\HM)$, and similarly for the second factor with $\gamma_-$.
\end{remark}

\section{The standard hyperbolic Dirac operator}\label{sec:standard}

Throughout this section $\gring$ is a metric of arbitrary signature on $M$, $\Dring$ its Levi-Civita connection and $\Dring^H$ the isotropic extension of $\Dring$.

\subsection{Definition}

\begin{definition}[Standard hyperbolic Dirac operator]\label{def:DH}
For any local frame $\{e_k\}$ of $TM$ with dual coframe $\{\theta^k\}$, put
\begin{equation}\label{eq:DH}
\dslash_H^{\pm}\Psi:=\sum_{k=1}^n(\theta^k)_\pm\,\Dring^H_{e_k}\Psi,\qquad \DiracH:=\dslash_H^{+}+\dslash_H^{-},\qquad \Psi\in\sec\Cl(\HM),
\end{equation}
where $(\theta^k)_\pm=\gamma_\pm(\gring^\sharp\theta^k)\in\sec H_\pm$ acts by left Clifford multiplication. $\DiracH$ is the \emph{standard hyperbolic Dirac operator} (or \emph{mother-algebra Dirac operator}), and $\dslash_H^{\pm}$ are its \emph{positive} and \emph{negative halves}.
\end{definition}

\begin{proposition}[Well-definedness and metric independence]\label{prop:welldef}\leavevmode\vspace*{-\baselineskip}
\begin{enumerate}[label=(\alph*),topsep=0pt]
\item $\dslash_H^{\pm}$ and $\DiracH$ do not depend on the local frame.
\item With $\partial^\pi:=\sum_k\theta^k\Dring^H_{e_k}$,
\begin{equation}\label{eq:DH-pi}
\DiracH=\sqrt2\,\partial^\pi=\sqrt2\sum_{k=1}^n\theta^k\,\Dring^H_{e_k}.
\end{equation}
In particular, apart from the connection $\Dring^H$, $\DiracH$ involves only the canonical tensor $\sum_k\theta^k\otimes e_k$ and not the splitting $H_+\oplus H_-$.
\item $\DiracH(f\Psi)=\sqrt2\,df\,\Psi+f\,\DiracH\Psi$ for $f\in C^\infty(M)$, and $\dslash_H^\pm(f\Psi)=(df)_\pm\Psi+f\,\dslash_H^\pm\Psi$.
\end{enumerate}
\end{proposition}
\begin{proof}
(a) $\sum_k\theta^k\otimes e_k\in\sec(T^*M\otimes TM)$ is the identity endomorphism, and $\sum_k\gring^\sharp\theta^k\otimes e_k$ is $\gring^{-1}$; both are frame-independent, hence so is $\sum_k(\theta^k)_\pm\otimes e_k=\tfrac1{\sqrt2}\sum_k(\pm\gring^\sharp\theta^k\oplus\theta^k)\otimes e_k$. Explicitly, if $e'_l=A^k{}_le_k$, then $\theta'^l=(A^{-1})^l{}_m\theta^m$ and, since $\xi\mapsto\xi_\pm$ is a bundle map and $Z\mapsto\Dring^H_Z$ is $C^\infty(M)$-linear,
$$\textstyle\sum_l(\theta'^l)_\pm\Dring^H_{e'_l}=\sum_{k,l,m}(A^{-1})^l{}_m A^k{}_l\,(\theta^m)_\pm\Dring^H_{e_k}=\sum_k(\theta^k)_\pm\Dring^H_{e_k},$$
so the local expressions agree on overlaps and define global operators $\dslash_H^\pm$ and $\DiracH$.

(b) Here $\theta^k=0\oplus\theta^k\in T^*M\subset\HM$. By Lemma~\ref{lem:splitting}(b), $(\theta^k)_++(\theta^k)_-=\sqrt2\,\theta^k$ (the $TM$-components $\pm\tfrac1{\sqrt2}\gring^\sharp\theta^k$ cancel), so by distributivity
$$\textstyle\DiracH\Psi=\sum_k\big((\theta^k)_++(\theta^k)_-\big)\Dring^H_{e_k}\Psi=\sqrt2\sum_k\theta^k\,\Dring^H_{e_k}\Psi=\sqrt2\,\partial^\pi\Psi .$$
The multiplication $\xi\otimes\Psi\mapsto\xi\Psi$ uses only $T^*M\subset\HM\subset\Cl(\HM)$, not $\gring^\sharp$: $\gring$ enters $\DiracH$ only through $\Dring^H$, whereas each half also depends on $\gring^\sharp$ and on $H_\pm$.

(c) $\Dring^H$ is a connection on the vector bundle $\Cl(\HM)$, so $\Dring^H_{e_k}(f\Psi)=e_k(f)\Psi+f\,\Dring^H_{e_k}\Psi$, and functions commute with Clifford multiplication. Hence
$$\textstyle\dslash_H^\pm(f\Psi)=\sum_ke_k(f)\,(\theta^k)_\pm\Psi+f\,\dslash_H^\pm\Psi=(df)_\pm\Psi+f\,\dslash_H^\pm\Psi,$$
where we used the linearity of $\xi\mapsto\xi_\pm$ and $df=\sum_ke_k(f)\theta^k$ (both sides take the value $e_l(f)$ on $e_l$). Adding the two halves and using $(df)_++(df)_-=\sqrt2\,df$ (Lemma~\ref{lem:splitting}(b)) gives $\DiracH(f\Psi)=\sqrt2\,df\,\Psi+f\,\DiracH\Psi$.
\end{proof}

\begin{proposition}[Intrinsic form in the hyperbolic frame]\label{prop:intrinsic}
Let $\{e_k\}$ be a $\gring$-orthonormal frame, $\eta_k=\gring(e_k,e_k)=\pm1$, and $\{\sigma_k,\sigma_{n+k}\}$ the Witt-induced orthonormal frame of $\HM$. Then $(\theta^k)_+=\sigma_k$ and $(\theta^k)_-=\sigma_{n+k}$ if $\eta_k=1$, while $(\theta^k)_+=\sigma_{n+k}$ and $(\theta^k)_-=\sigma_k$ if $\eta_k=-1$. Hence
\begin{eqnarray}\label{eq:intrinsic}
\dslash_H^{+}=\sum_{\eta_k=1}\sigma_k\Dring^H_{e_k}+\sum_{\eta_k=-1}\sigma_{n+k}\Dring^H_{e_k},\nonumber \\ 
\dslash_H^{-}=\sum_{\eta_k=1}\sigma_{n+k}\Dring^H_{e_k}+\sum_{\eta_k=-1}\sigma_{k}\Dring^H_{e_k},\\
\DiracH=\sum_{k=1}^n(\sigma_k+\sigma_{n+k})\,\Dring^H_{e_k}.\nonumber
\end{eqnarray}
\end{proposition}
\begin{proof}
By Proposition~\ref{prop:welldef}(a) we may compute in the orthonormal frame $\{e_k\}$. Since $\gring(e_k,e_l)=\eta_k\delta_{kl}$, we have $\gring^\flat e_k=\eta_k\theta^k$, hence $\gring^\sharp\theta^k=\eta_k^{-1}e_k=\eta_ke_k$, and by \eqref{eq:Hpm}
$$(\theta^k)_\pm=\gamma_\pm(\eta_ke_k)=\tfrac1{\sqrt2}\big(\pm\eta_ke_k\oplus\theta^k\big).$$
For $\eta_k=1$ this is $\tfrac1{\sqrt2}(\pm e_k\oplus\theta^k)$, i.e.\ $(\theta^k)_+=\sigma_k$, $(\theta^k)_-=\sigma_{n+k}$ by \eqref{eq:orthonormal}; for $\eta_k=-1$ the sign of $e_k$ is reversed and the roles of $\sigma_k$, $\sigma_{n+k}$ are exchanged. Inserting this into \eqref{eq:DH} and splitting the sum according to $\eta_k=\pm1$ gives $\dslash_H^\pm$, and since $(\theta^k)_++(\theta^k)_-=\sigma_k+\sigma_{n+k}$ in both cases, also $\DiracH$. Consistently, $((\theta^k)_+)^2=\eta_k$ (Lemma~\ref{lem:splitting}(b)), as for $e_k$ in $\Cl(TM,\gring)$.
\end{proof}

\begin{remark}[The Lorentzian case]\label{rem:lorentz}
Let $\gring=\eta$ have signature $(1,3)$, with $\eta_1=1$, $\eta_2=\eta_3=\eta_4=-1$. By \eqref{eq:intrinsic}
$$\textstyle\dslash_H^{+}=\sigma_1\Dring^H_{e_1}+\sum_{k=2}^4\sigma_{4+k}\Dring^H_{e_k},\qquad \dslash_H^{-}=\sigma_5\Dring^H_{e_1}+\sum_{k=2}^4\sigma_{k}\Dring^H_{e_k}.$$
The positive half uses the positive vector $\sigma_1$ in the time direction and the negative vectors $\sigma_6,\sigma_7,\sigma_8$ in the spatial ones: $\{\sigma_1,\sigma_6,\sigma_7,\sigma_8\}$ is an orthonormal frame of $H_+\simeq\mathbb R^{1,3}$ and $\Cl(H_+)\simeq\Cl(TM,\eta)\simeq M_2(\mathbb H)$ is the spacetime algebra; dually, $\{\sigma_5,\sigma_2,\sigma_3,\sigma_4\}$ spans $H_-\simeq\mathbb R^{3,1}$, with $\Cl(H_-)\simeq M_4(\mathbb R)$ the Majorana algebra. Thus \eqref{eq:tensor-iso} reads $M_{16}(\mathbb R)\simeq\Cl(\mathbb R^{1,3})\wtens\Cl(\mathbb R^{3,1})$. The assignment of the $\sigma$'s depends on the time direction $e_1$, but $H_\pm$ and $\dslash_H^\pm$ depend only on $\eta$, and the Clifford coefficients of $\DiracH$ do not see the signature, $\sigma_k+\sigma_{4+k}=\sqrt2\,\theta^k$ being null, since it lies in $T^*M$, which is totally isotropic in $\HM$; $\eta$ enters $\DiracH$ only through $\Dring$. On the canonical ideal (Corollary~\ref{cor:hodge}), $\dslash_H^\pm$ give $d\mp\delta$, the Dirac operators of $\Cl(M,\pm\eta)$.
\end{remark}

\subsection{Principal symbols}

\begin{proposition}\label{prop:symbol}\leavevmode\vspace*{-\baselineskip}
\begin{enumerate}[label=(\alph*),topsep=0pt]
\item The principal symbols are $\sigma_{\dslash_H^\pm}(\xi)=\xi_\pm$ and $\sigma_{\DiracH}(\xi)=\sqrt2\,\xi$, for $\xi\in T^*M$. Hence $\sigma_{\dslash_H^\pm}(\xi)^2=\pm|\xi|^2_\gring$, $\sigma_{\dslash_H^+}(\xi)\sigma_{\dslash_H^-}(\xi)+\sigma_{\dslash_H^-}(\xi)\sigma_{\dslash_H^+}(\xi)=0$, and $\sigma_{\DiracH}(\xi)^2=2\langle\xi,\xi\rangle=0$.
\item $\Cl(\HM)$, with left Clifford multiplication by $\Cl(H_\pm)\simeq\Cl(TM,\pm\gring)$, is a Clifford module bundle over $\Cl(TM,\pm\gring)$, and $\Dring^H$ is a Clifford connection for it: $\Dring^H_Z(\gamma_\pm(Y_*)\Psi)=\gamma_\pm(\Dring_ZY_*)\Psi+\gamma_\pm(Y_*)\Dring^H_Z\Psi$. Thus $\dslash_H^{+}$ (resp.\ $\dslash_H^{-}$) is the Dirac operator of this Clifford module for $\gring$ (resp.\ $-\gring$); in particular $\dslash_H^\pm$ are of Dirac type, and $(\dslash_H^\pm)^2$ are generalized Laplacians for $\pm\gring$.
\end{enumerate}
\end{proposition}
\begin{proof}
(a) For a first-order operator $P$ the principal symbol is determined by $\sigma_P(df)\Psi=P(f\Psi)-fP\Psi$, $f\in C^\infty(M)$, and is $C^\infty(M)$-linear in $df$; since every $\xi\in T^*_xM$ equals $(df)_x$ for some $f$, Proposition~\ref{prop:welldef}(c) gives $\sigma_{\dslash_H^\pm}(\xi)=\xi_\pm$ and $\sigma_{\DiracH}(\xi)=\sqrt2\,\xi$. By Lemma~\ref{lem:splitting}(b), $\xi_\pm^2=\pm\gring^{-1}(\xi,\xi)=\pm|\xi|^2_\gring$ and $\xi_+\xi_-+\xi_-\xi_+=0$. Finally, $\xi=0\oplus\xi$ is isotropic, $\langle\xi,\xi\rangle=2\xi(0)=0$, so $(\sqrt2\,\xi)^2=2\langle\xi,\xi\rangle=0$; equivalently, $(\xi_++\xi_-)^2=|\xi|^2_\gring-|\xi|^2_\gring+0=0$.

(b) By Lemma~\ref{lem:splitting}(a), $\hat\gamma_\pm:\Cl(TM,\pm\gring)\to\Cl(H_\pm)\subset\Cl(\HM)$ are unital homomorphisms of algebra bundles, so $u\cdot\Psi:=\hat\gamma_\pm(u)\Psi$ is, by associativity of the Clifford product, a left module structure. Since $\Dring\gring=0$, Lemma~\ref{lem:splitting}(d) gives $\Dring^H\gamma_\pm=\gamma_\pm\Dring$, and as $\Dring^H$ is a derivation of the Clifford product \PartI{Lemma~7.2},
$$\Dring^H_Z\big(\gamma_\pm(Y_*)\Psi\big)=\big(\Dring^H_Z\gamma_\pm(Y_*)\big)\Psi+\gamma_\pm(Y_*)\Dring^H_Z\Psi=\gamma_\pm(\Dring_ZY_*)\Psi+\gamma_\pm(Y_*)\Dring^H_Z\Psi .$$
Hence $\Dring^H$ is a Clifford connection and $\dslash_H^\pm=\sum_k\gamma_\pm(\gring^\sharp\theta^k)\Dring^H_{e_k}$ is the associated Dirac operator (using $\gring^\sharp$ for both factors; with $(-\gring)^\sharp$ one gets $-\dslash_H^-$). By (a), $\sigma_{\dslash_H^\pm}(\xi)^2=\pm|\xi|^2_\gring=|\xi|^2_{\pm\gring}$, so $\dslash_H^\pm$ are of Dirac type and $(\dslash_H^\pm)^2$, with symbol $\sigma_{\dslash_H^\pm}(\xi)^2$, are generalized Laplacians for $\pm\gring$.
\end{proof}

Thus the mother-algebra structure is reflected at the level of symbols: $\DiracH$ is the sum of two Dirac-type operators, one for $\gring$ and one for $-\gring$, whose squared symbols cancel. In particular $\DiracH$ is \emph{not} elliptic: it is a first-order operator with isotropic (null) symbol, the differential-operator counterpart of the isotropy of $T^*M\subset\HM$.

\subsection{Realization on multiforms}

The following theorem identifies $\DiracH$ completely. Let $E:=\Ext TM$, with the connection induced by $\Dring$, and let $d^{E}$ be the exterior covariant derivative on $E$-valued forms $\Ext T^*M\otimes E$.

\begin{theorem}[Realization of $\Cl(\HM)$ and of $\DiracH$]\label{thm:realization}\leavevmode\vspace*{-\baselineskip}
\begin{enumerate}[label=(\alph*),topsep=0pt]
\item The map
$$\Lambda:\Ext T^*M\otimes\Ext TM\longrightarrow\Cl(\HM),\qquad \Lambda(\alpha\otimes\lambda):=s(\alpha)\,\fH\,s(\lambda),$$
is a well-defined isomorphism of vector bundles (it uses no metric and no orientation). Under $\Lambda$, left multiplication by $Y^*\in T^*M$ and by $Y_*\in TM$ act as $\sqrt2\,Y^*\wedge\otimes1$ and\footnote{$i_{Y_*}:\Ext^rT^*M\to\Ext^{r-1}T^*M$ is the interior product with $Y_*\in TM$, $(i_{Y_*}\alpha)(W_1,\dots,W_{r-1})=\alpha(Y_*,W_1,\dots,W_{r-1})$: the metric-free antiderivation of degree $-1$ with $i_{Y_*}\xi=\xi(Y_*)$ for $\xi\in T^*M$ (so $i_{e_k}\theta^l=\delta_k^l$). Under the Chevalley identification $\Cl(\HM)\simeq\Ext\HM$ it coincides with the left contraction $\lrcorner$ induced by $\langle\,,\,\rangle$, i.e.\ $i_{Y_*}\alpha=Y_*\lrcorner\alpha$ for $\alpha\in\Ext T^*M$, because $\langle Y_*,\xi\rangle=\xi(Y_*)$ for $\xi\in T^*M$; we keep the notation $i_{Y_*}$ to stress that no metric on $M$ is involved. The factor $\otimes1$ means that it acts on $\Ext T^*M$ only. This follows from \eqref{eq:fock-s}: as $e_k\fH=0$ and $e_k\theta^l+\theta^le_k=2\delta_k^l$, moving $e_k$ through $\alpha$ gives $2\,i_{e_k}\alpha$ (Fock representation). It differs from $i_\rho=\theta_\rho\lrcorner=i_{\gring^\sharp\theta_\rho}$ in Proposition~\ref{prop:287}, which uses $\gring$.} $\sqrt2\,i_{Y_*}\otimes1$, and $\Dring^H$ corresponds to the tensor product connection $\Dring\otimes1+1\otimes\Dring$.
\item Consequently
$$\DiracH\,\Lambda=\Lambda\circ 2\,d^{E},\qquad \dslash_H^{\pm}\Lambda=\Lambda\circ\sum_k\big(\theta^k\cdot_{\pm\gring}\big)\Dring_{e_k},$$
where $\theta^k\cdot_{\pm\gring}=\theta^k\wedge\pm\,i_{\gring^\sharp\theta^k}$ is Clifford multiplication in $\Cl(M,\pm\gring)\simeq\Ext T^*M$, acting on the first factor.\footnote{For $\xi\in T^*M$, $\xi\cdot_{\pm\gring}:=\xi\wedge(\cdot)\pm i_{\gring^\sharp\xi}(\cdot)$ denotes left Clifford multiplication by $\xi$ in $\Cl(M,\pm\gring)\simeq\Ext T^*M$. For $+\gring$ it is the product $\xi A=\xi\lrcorner A+\xi\wedge A$ of Section~\ref{sec:classical}. For $-\gring$ the contraction changes sign, since $(-\gring)^\sharp=-\gring^\sharp$ (cf.\ \eqref{eq:minus-g}). It appears here because, by (a), $(\theta^k)_\pm=\tfrac1{\sqrt2}(\pm\gring^\sharp\theta^k\oplus\theta^k)$ acts under $\Lambda$ as $\theta^k\wedge(\cdot)\pm i_{\gring^\sharp\theta^k}(\cdot)$. The same notation is used in Corollary~\ref{cor:hodge}, Theorems~\ref{thm:RCW-realization} and~\ref{thm:spin-hodge}, and Proposition~\ref{prop:DK}.} That is, $\dslash_H^{+}$ (resp.\ $\dslash_H^-$) is the standard Dirac operator of $\Cl(M,\gring)$ (resp.\ $\Cl(M,-\gring)$) twisted by $E=\Ext TM$.
\end{enumerate}
\end{theorem}
\begin{proof}
(a) Since $\fH$ is a global section of $\Cl(\HM)$ and $\Ext TM$, $\Ext T^*M$ are subalgebra bundles, $\Lambda$ is a well-defined bundle map. Fibrewise, multiplication $\RH\fH\otimes\fH\RH\to\RH$ is surjective, because $\RH$ is simple and so the two-sided ideal $\RH\fH\RH$ is all of $\RH$. As both sides have dimension $2^{2n}$, it is an isomorphism, and composing with the isomorphisms $\alpha\mapsto s(\alpha)\fH$, $\lambda\mapsto\fH s(\lambda)$ of \PartI{Theorem~3.1(v),(vi)} gives that $\Lambda$ is fibrewise bijective. The action of $Y^*$ and $Y_*$ is \eqref{eq:fock-s}. Since $\Dring^H$ is a derivation of the Clifford product, $\Dring^H\fH=0$, $\Dring^H$ restricts to $\Dring$ on $\Ext TM$ and $\Ext T^*M$ \PartI{Proposition~7.4}, and $s$ commutes with the degree-preserving operators $\Dring_Z$, we get $\Dring^H_Z\Lambda(\alpha\otimes\lambda)=\Lambda(\Dring_Z\alpha\otimes\lambda+\alpha\otimes\Dring_Z\lambda)$.

(b) For $\omega\in\sec(\Ext T^*M\otimes E)$, \eqref{eq:DH-pi} and the two parts of (a) give $\DiracH\Lambda(\omega)=\sqrt2\sum_k\theta^k\,\Lambda(\Dring_{e_k}\omega)=\sqrt2\cdot\sqrt2\,\Lambda\big(\sum_k\theta^k\wedge\Dring_{e_k}\omega\big)$, where $\Dring=\Dring\otimes1+1\otimes\Dring$. Since $\Dring$ is torsion-free, $\sum_k\theta^k\wedge\Dring_{e_k}=d^E$, as for $d=\dslash\wedge$ in Proposition~\ref{prop:278}: on $\alpha\otimes\lambda$, $\alpha\in\Ext^rT^*M$, both give $d\alpha\otimes\lambda+(-1)^r\alpha\wedge\Dring\lambda$. Likewise $(\theta^k)_\pm=\tfrac1{\sqrt2}(\pm\gring^\sharp\theta^k\oplus\theta^k)$ acts by (a) as $\theta^k\wedge\pm\,i_{\gring^\sharp\theta^k}=\theta^k\cdot_{\pm\gring}$ on the first factor, so $\dslash_H^\pm\Lambda=\Lambda\circ\sum_k(\theta^k\cdot_{\pm\gring})\Dring_{e_k}$.
\end{proof}

\begin{remark}
$\RH\fH\simeq\Ext V^*$ is a left and $\fH\RH\simeq\Ext V$ a right $\RH$-module, and Theorem~\ref{thm:realization}(a) is the bundle version of $\RH\simeq S\otimes S^\star\simeq\End(S)$, $S=\RH\fH$ (column $\otimes$ row in $M_{2^n}(\mathbb R)$). In the presence of $\gring$, $\Ext TM\simeq\Ext T^*M\simeq\Cl(M,\pm\gring)$, so that $\Cl(\HM)\simeq\Cl(M,\gring)\otimes\Cl(M,\gring)$ as vector bundles, with $\DiracH$ acting as $2d^E$; but note that the algebra structure of $\Cl(\HM)$ is the graded tensor product of \eqref{eq:tensor-iso}, not this one.
\end{remark}

Restricting to $\lambda=1$ one obtains the canonical left ideal $\Cl(\HM)\fH$, which is preserved by $\dslash_H^\pm$ because $\fH$ is parallel and these operators act by left multiplication.

\begin{corollary}[Hodge--de Rham form on the canonical ideal]\label{cor:hodge}
Let $\Phi_0:\Ext T^*M\to\Cl(\HM)\fH$, $\Phi_0(\alpha)=s(\alpha)\fH$ (a global isomorphism). Then
$$\dslash_H^{+}\Phi_0=\Phi_0\circ(d-\delta)=\Phi_0\circ\dslash,\qquad \dslash_H^{-}\Phi_0=\Phi_0\circ(d+\delta)=\Phi_0\circ\dslash_{-\gring},\qquad \DiracH\Phi_0=\Phi_0\circ2d .$$
On the subalgebra $\Ext T^*M\subset\Cl(\HM)$ (not an ideal), left multiplication by $\theta^k$ is exterior multiplication, so $\DiracH\alpha=\sqrt2\,d\alpha$ for $\alpha\in\sec\Ext T^*M$.
\end{corollary}
\begin{proof}
Since $\Ext^0TM=\mathbb R$, $\Phi_0(\alpha)=\Lambda(\alpha\otimes1)$, so $\Phi_0$ is the restriction of $\Lambda$ to $\Ext T^*M\otimes1$; it is a global isomorphism onto $\Cl(\HM)\fH$ by Theorem~\ref{thm:realization}(a) and \eqref{eq:fock}. The constant section $1$ of $E$ is $\Dring$-parallel, so the operators of Theorem~\ref{thm:realization}(b) preserve $\Ext T^*M\otimes1$ and act there on $\alpha$ only. For the halves, $\sum_k\theta^k\cdot_{\gring}\Dring_{e_k}=\theta^k\wedge\Dring_{e_k}+\theta^k\lrcorner\Dring_{e_k}=\dslash=d-\delta$ by Definition~\ref{def:275} and Proposition~\ref{prop:278}, while $\theta^k\cdot_{-\gring}=\theta^k\wedge-\theta^k\lrcorner$ gives $\dslash_{-\gring}=d+\delta$ by \eqref{eq:minus-g}. For $\DiracH$, $d^E(\alpha\otimes1)=d\alpha\otimes1+(-1)^r\alpha\wedge\Dring1=d\alpha\otimes1$, so $\DiracH\Phi_0=\Phi_0\circ2d$, in agreement with $(d-\delta)+(d+\delta)=2d$. Finally, on the subalgebra $\Ext T^*M$, $\Dring^H_{e_k}\alpha=\Dring_{e_k}\alpha\in\sec\Ext T^*M$ \PartI{Proposition~7.4} and $\theta^k\beta=\theta^k\wedge\beta$ there by \eqref{eq:witt}, so $\DiracH\alpha=\sqrt2\sum_k\theta^k\wedge\Dring_{e_k}\alpha=\sqrt2\,d\alpha$ since $\Dring$ is torsion-free.
\end{proof}

Thus the positive half of the hyperbolic Dirac operator reproduces exactly the standard Dirac operator $\dslash=d-\delta$ of $\Cl(M,\gring)$ on the multiform sector, and the negative half reproduces the Dirac operator of the opposite metric.

\subsection{The square of $\DiracH$}

\begin{theorem}[Square of the standard hyperbolic Dirac operator]\label{thm:square-DH}
Define the \emph{hyperbolic Laplacian} $\Diamondop_H:=(\dslash_H^+)^2+(\dslash_H^-)^2$.
\begin{enumerate}[label=(\alph*)]
\item $\DiracH^{\,2}=\Diamondop_H+\{\dslash_H^+,\dslash_H^-\}$, where $(\dslash_H^\pm)^2$ are generalized Laplacians for $\pm\gring$ and $\{\dslash_H^+,\dslash_H^-\}$ is a first-order operator with vanishing principal symbol of order two; the second-order parts of $(\dslash_H^+)^2$ and $(\dslash_H^-)^2$ cancel in $\DiracH^{\,2}$.
\item $\DiracH^{\,2}$ is the zeroth-order operator
$$\DiracH^{\,2}\Psi=\tfrac12\sum_{k,l}\theta^k\theta^l\,\big[\underline\Omega(e_k,e_l),\Psi\big],\qquad \underline\Omega(Z_1,Z_2)=R^m{}_n(Z_1,Z_2)\,e_m\wedge\theta^n,$$
and under $\Lambda$ it is $4R^{E}\wedge$, where $R^E\in\sec(\Ext^2T^*M\otimes\End E)$ is the curvature of the connection induced by $\Dring$ on $E=\Ext TM$.
\item On the canonical ideal, $(\dslash_H^{+})^2\Phi_0=\Phi_0\Diamondop$, $(\dslash_H^{-})^2\Phi_0=-\Phi_0\Diamondop$, $\{\dslash_H^+,\dslash_H^-\}\Phi_0=0$, and $\DiracH^{\,2}\Phi_0=\Diamondop_H\Phi_0=0$. In particular $\Diamondop_H=\Diamondop_\gring\oplus\Diamondop_{-\gring}$ with $\Diamondop_{-\gring}=-\Diamondop_\gring$.
\end{enumerate}
\end{theorem}
\begin{proof}
(a) Since $\DiracH=\dslash_H^++\dslash_H^-$, expanding the square gives
$$\DiracH^{\,2}=(\dslash_H^+)^2+(\dslash_H^-)^2+\dslash_H^+\dslash_H^-+\dslash_H^-\dslash_H^+=\Diamondop_H+\{\dslash_H^+,\dslash_H^-\}.$$
By Proposition~\ref{prop:symbol}(b), $(\dslash_H^\pm)^2$ are generalized Laplacians for $\pm\gring$. The principal symbol of order two of a product of first-order operators is the product of their principal symbols. Hence, by Proposition~\ref{prop:symbol}(a), the order-two symbol of $\{\dslash_H^+,\dslash_H^-\}$ is $\xi_+\xi_-+\xi_-\xi_+=0$. So $\{\dslash_H^+,\dslash_H^-\}$ is of first order. The order-two symbols of $(\dslash_H^+)^2$ and $(\dslash_H^-)^2$ are $\xi_+^2=|\xi|^2_\gring$ and $\xi_-^2=-|\xi|^2_\gring$. They add up to zero, in agreement with $\sigma_{\DiracH}(\xi)^2=2\langle\xi,\xi\rangle=0$. Thus the second-order parts cancel in $\DiracH^{\,2}$.

(b) Write $\DiracH=\sqrt2\,\partial^\pi$, $\partial^\pi=\sum_k\theta^k\Dring^H_{e_k}$ (Proposition~\ref{prop:welldef}(b)) and let $\Dring_Ze_l=\omega_l{}^m(Z)e_m$. By the Leibniz rule and $\Dring^H_{e_k}\theta^l=-\omega_m{}^l(e_k)\theta^m$,
$$(\partial^\pi)^2=-\theta^k\theta^m\omega_m{}^l(e_k)\Dring^H_{e_l}+\theta^k\theta^l\,\Dring^H_{e_k}\Dring^H_{e_l}.$$
Since $\theta^k\theta^l=-\theta^l\theta^k$ for all $k,l$ by \eqref{eq:witt}, the second term is $\tfrac12\theta^k\theta^l\big(R^{\Cl}(e_k,e_l)+\Dring^H_{[e_k,e_l]}\big)$, with $R^{\Cl}$ the curvature of $\Dring^H$ on $\Cl(\HM)$. As $\Dring$ is torsion-free, $[e_k,e_l]=(\omega_l{}^m(e_k)-\omega_k{}^m(e_l))e_m$. Hence $\tfrac12\theta^k\theta^l\Dring^H_{[e_k,e_l]}=\theta^k\theta^l\omega_l{}^m(e_k)\Dring^H_{e_m}$, which cancels the first term. Finally, $R^{\Cl}(Z_1,Z_2)$ is the derivation extending $j_*(R(Z_1,Z_2))$, i.e.\ $\tfrac12[\underline\Omega(Z_1,Z_2),\cdot\,]$ \PartI{Lemma~4.3}. So $\DiracH^{\,2}=2(\partial^\pi)^2=\tfrac12\theta^k\theta^l[\underline\Omega(e_k,e_l),\cdot\,]$. No derivative of $\Psi$ remains, so the operator is of order zero. This is the torsion-free case of Theorem~\ref{thm:square-general} below. Under $\Lambda$, Theorem~\ref{thm:realization}(b) gives $\DiracH^{\,2}\Lambda=\Lambda\circ4(d^E)^2$. For $\alpha\in\Ext^rT^*M$, $d^E(\alpha\otimes\lambda)=d\alpha\otimes\lambda+(-1)^r\alpha\wedge\Dring\lambda$. Applying $d^E$ again, $d^2=0$ and the two mixed terms $\pm\,d\alpha\wedge\Dring\lambda$ cancel. What remains is $\alpha\wedge R^E\lambda$, i.e.\ $(d^E)^2=R^E\wedge$, and so $\DiracH^{\,2}\leftrightarrow4R^E\wedge$.

(c) By Corollary~\ref{cor:hodge}, $\dslash_H^\pm$ preserve $\Cl(\HM)\fH$ and $\dslash_H^\pm\Phi_0=\Phi_0\circ(d\mp\delta)$. Hence $(\dslash_H^\pm)^2\Phi_0=\Phi_0\circ(d\mp\delta)^2$. By Proposition~\ref{prop:278}, $(d-\delta)^2=\dslash^{\,2}=\Diamondop$. By \eqref{eq:minus-g}, $(d+\delta)^2=d\delta+\delta d=-\Diamondop$. For the anticommutator, $(d-\delta)(d+\delta)+(d+\delta)(d-\delta)=2d^2-2\delta^2=0$, since $d^2=0$ and $\delta^2=0$. Therefore $\{\dslash_H^+,\dslash_H^-\}\Phi_0=0$. Likewise $\DiracH^{\,2}\Phi_0=\Phi_0\circ(2d)^2=0$. Consistently with (b), $R^E$ acts on the factor $\lambda=1$, which is $\Dring$-parallel, so $4R^E\wedge$ vanishes on $\Ext T^*M\otimes1$. By (a), $\Diamondop_H\Phi_0=\DiracH^{\,2}\Phi_0-\{\dslash_H^+,\dslash_H^-\}\Phi_0=0$. Equivalently, $\Diamondop_H\Phi_0=\Phi_0\circ(\Diamondop_\gring+\Diamondop_{-\gring})$, with $\Diamondop_\gring=\Diamondop$ and $\Diamondop_{-\gring}=(d+\delta)^2=-\Diamondop$.
\end{proof}

Theorem~\ref{thm:square-DH} is the hyperbolic counterpart of $\dslash^{\,2}=\Diamondop$. The genuine Laplace-type operators are the squares $(\dslash_H^\pm)^2$ of the two halves, while the full operator squares to a curvature term. This is consistent with the null symbol of $\DiracH$ and with the fact that, under $\Lambda$, $\DiracH$ is (twice) an exterior covariant derivative rather than a Dirac operator.

\subsection{Hyperbolic Poincar\'e duality}

Under the Chevalley identification $\Cl(\HM)\simeq\Ext\HM$, Clifford multiplication by $\mathbf Y\in\HM$ splits as $\mathbf Y\lrcorner+\mathbf Y\wedge$ (contraction and exterior product with respect to $\langle\,,\,\rangle$). Accordingly,
\begin{equation}\label{eq:DH-decomp}
\DiracH=\DiracH\lrcorner+\DiracH\wedge,\qquad \DiracH\lrcorner\Psi:=\sqrt2\sum_k\theta^k\lrcorner\Dring^H_{e_k}\Psi,\qquad \DiracH\wedge\Psi:=\sqrt2\sum_k\theta^k\wedge\Dring^H_{e_k}\Psi,
\end{equation}
and likewise for $\dslash_H^\pm$. Define the \emph{hyperbolic Poincar\'e (Hodge) operator} $\star_H\Psi:=\tilde\Psi\,\varpi$, which is a global bundle automorphism of $\Cl(\HM)$ mapping $\Ext^r\HM$ onto $\Ext^{2n-r}\HM$.

The following theorem holds for the isotropic extension of an arbitrary linear connection; we state it here for $\Dring$ and come back to the general case in Section~\ref{sec:RCW}.

\begin{theorem}[Hyperbolic Poincar\'e duality]\label{thm:duality}
For $\Psi\in\sec\Ext^r\HM$,
\begin{equation}\label{eq:duality}
\DiracH\lrcorner\,\star_H\Psi=(-1)^r\star_H(\DiracH\wedge\Psi),\qquad \DiracH\wedge\star_H\Psi=(-1)^{r-1}\star_H(\DiracH\lrcorner\Psi),
\end{equation}
and the same identities hold for $\dslash_H^{+}$ and $\dslash_H^{-}$.
\end{theorem}
\begin{proof}
We use four facts. (i) $\Dring^H$ preserves the grade of $\Ext\HM$ and commutes with reversion: in a local orthonormal frame it acts as $Z(\cdot)+[X_{\Omega(Z)},\cdot\,]$ (cf.\ the proof of \PartI{Proposition~7.4(c)}), and $[X,\cdot\,]$, $X\in\Ext^2\HV$, is the derivation extending an element of $\mathfrak{so}(\HV)$, hence grade-preserving, with $\widetilde{[X,u]}=[\tilde u,\tilde X]=[X,\tilde u]$ since $\tilde X=-X$. (ii) $\varpi$ is $\Dring^H$-parallel \PartI{Proposition~7.4(c)}. (iii) For $\mathbf y\in\HV$ and $B\in\Ext^r\HV$, $\mathbf y\lrcorner(B\varpi)=(\mathbf y\wedge B)\varpi$ and $\mathbf y\wedge(B\varpi)=(\mathbf y\lrcorner B)\varpi$: indeed $B\varpi\in\Ext^{2n-r}\HV$ (in an orthonormal basis, $\sigma_{i_1}\cdots\sigma_{i_r}\varpi$, $i_1<\dots<i_r$, is $\pm$ the product of the $\sigma_j$ with $j\notin\{i_1,\dots,i_r\}$), and comparing grades in $\mathbf y(B\varpi)=(\mathbf y\lrcorner B)\varpi+(\mathbf y\wedge B)\varpi$ gives both identities. (iv) For a vector $\mathbf y$ and $B\in\Ext^r\HV$, $\mathbf y\wedge\tilde B=(-1)^r\widetilde{\mathbf y\wedge B}$ and $\mathbf y\lrcorner\tilde B=(-1)^{r-1}\widetilde{\mathbf y\lrcorner B}$. Then
$$\theta^k\lrcorner\Dring^H_{e_k}(\tilde\Psi\varpi)=\theta^k\lrcorner\big(\widetilde{\Dring^H_{e_k}\Psi}\,\varpi\big)=\big(\theta^k\wedge\widetilde{\Dring^H_{e_k}\Psi}\big)\varpi=(-1)^r\,\widetilde{\theta^k\wedge\Dring^H_{e_k}\Psi}\;\varpi,$$
which is the first identity, and the second is obtained in the same way. Since (iii) and (iv) hold for any vector, the argument applies verbatim with $(\theta^k)_\pm$ in place of $\theta^k$.
\end{proof}

Theorem~\ref{thm:duality} is the hyperbolic generalization of the identity $\dslash\lrcorner\star=(-1)^r\star\dslash\wedge$ of \cite[Eq.~(4.154c)]{RodriguesCapelas2016}. Note that the grading, contraction and Hodge operator are those of $(\HM,\langle\,,\,\rangle)$; they do not coincide with those of $\Cl(M,\gring)$ on the multiform sector (for instance $\DiracH\lrcorner$ vanishes on the subalgebra $\Ext T^*M$, which is totally isotropic).

\section{The Dirac operator on Riemann--Cartan--Weyl spaces}\label{sec:RCW}

Let $(M,\gring,\nabla)$ be a Riemann--Cartan--Weyl space \cite[Definition~259]{RodriguesCapelas2016}: $\nabla$ is an arbitrary linear connection on $M$, with torsion $T$ and non-metricity $\nabla\gring$, and $\nabla^H$ is its isotropic extension. By \PartI{Lemma~7.2}, $\nabla^H$ is always compatible with $\langle\,,\,\rangle$ and with the Clifford product, and by \PartI{Proposition~7.4} the sections $\fH$ and $\varpi$ are always $\nabla^H$-parallel. As explained in \PartI{Remark~7.3}, the non-metricity of $\nabla$ is not detected by $\langle\,,\,\rangle$ but by the non-parallelism of the splitting $H_+\oplus H_-$.

\subsection{Definition}

\begin{definition}[Riemann--Cartan--Weyl hyperbolic Dirac operator]\label{def:DHnabla}
For any local frame $\{e_k\}$ of $TM$,
\begin{equation}\label{eq:DHnabla}
\dcon_H^{\pm}\Psi:=\sum_k(\theta^k)_\pm\,\nabla^H_{e_k}\Psi,\qquad \dcon_H:=\dcon_H^{+}+\dcon_H^{-}=\sqrt2\sum_k\theta^k\,\nabla^H_{e_k},\qquad \Psi\in\sec\Cl(\HM).
\end{equation}
\end{definition}

As in Proposition~\ref{prop:welldef}, these operators are frame-independent and $\dcon_H$ depends only on $\nabla$: it does not involve the metric $\gring$ at all, while its halves $\dcon_H^{\pm}$ do. For $\nabla=\Dring$ one recovers Definition~\ref{def:DH}: $\dcon_H^{\pm}=\dslash_H^{\pm}$ and $\dcon_H=\DiracH$, exactly as $\dcon=\dslash$ in the classical case. The halves are still of Dirac type, with symbols $\xi_\pm$; but when $\nabla\gring\neq0$, $\nabla^H$ is no longer a Clifford connection for the modules of Proposition~\ref{prop:symbol}(b), since $\nabla^H$ does not preserve $H_\pm$.

\subsection{Relation with the standard operator: torsion and non-metricity}

Let $K:=\nabla-\Dring$ be the distortion tensor, $K_Z\in\sec\End(TM)$. Decompose $K_Z=K^{A}_Z+K^{S}_Z$ into its $\gring$-skew and $\gring$-symmetric parts.

\begin{lemma}\label{lem:distortion}\leavevmode\vspace*{-\baselineskip}
\begin{enumerate}[label=(\alph*),topsep=0pt]
\item $\gring(K^{S}_ZY_*,W_*)=-\tfrac12(\nabla_Z\gring)(Y_*,W_*)$, so $K^S=0$ if and only if $\nabla\gring=0$; and $T(Y_*,W_*)=K_{Y_*}W_*-K_{W_*}Y_*$. In particular $K$ is determined by $T$ and $\nabla\gring$, and $K=0$ if and only if $\nabla=\Dring$.
\item $\nabla^H_Z-\Dring^H_Z$ is, on $\HM$, the endomorphism $j_*(K_Z)$ and, on $\Cl(\HM)$, the derivation $\tfrac12[\mathcal K_Z,\cdot\,]$, where
$$\mathcal K_Z:=K^k{}_l(Z)\,e_k\wedge\theta^l=\mathcal K^{A}_Z+\mathcal K^{S}_Z\in\sec\Ext^2\HM$$
is the canonical image of $K_Z\in\End(TM)\simeq TM\otimes T^*M$, and $\mathcal K^{A}_Z\in\sec(\Ext^2H_+\oplus\Ext^2H_-)$, $\mathcal K^{S}_Z\in\sec(H_+\wedge H_-)$ are the images of $K^A_Z$ and $K^S_Z$.
\item $\tfrac12[\mathcal K^{A}_Z,\cdot\,]$ preserves each subalgebra bundle $\Cl(H_\pm)\simeq\Cl(TM,\pm\gring)$, acting on both as the derivation extending the same endomorphism $K^A_Z$ of $TM$ (transported by $\gamma_\pm$), while $[\mathcal K^{S}_Z,\cdot\,]$ maps $H_+$ to $H_-$ and $H_-$ to $H_+$.
\end{enumerate}
\end{lemma}
\begin{proof}
(a) Write $K^A_Z$ and $K^S_Z$ for the parts with $\gring(K^A_ZY_*,W_*)=-\gring(Y_*,K^A_ZW_*)$ and $\gring(K^S_ZY_*,W_*)=\gring(Y_*,K^S_ZW_*)$. By definition, $(\nabla_Z\gring)(Y_*,W_*)=Z\gring(Y_*,W_*)-\gring(\nabla_ZY_*,W_*)-\gring(Y_*,\nabla_ZW_*)$. The same formula with $\Dring$ gives $0$. Subtracting, $(\nabla_Z\gring)(Y_*,W_*)=-\gring(K_ZY_*,W_*)-\gring(Y_*,K_ZW_*)$. The skew part cancels and the symmetric part doubles, so this equals $-2\gring(K^S_ZY_*,W_*)$. Since $\gring$ is non-degenerate, $K^S=0$ if and only if $\nabla\gring=0$. For the torsion, $T(Y_*,W_*)=\nabla_{Y_*}W_*-\nabla_{W_*}Y_*-[Y_*,W_*]$. Writing $\nabla=\Dring+K$ and using that $\Dring$ is torsion-free gives $T(Y_*,W_*)=K_{Y_*}W_*-K_{W_*}Y_*$. Now put $A(Z,Y_*,W_*):=\gring(K^A_ZY_*,W_*)$, skew in $(Y_*,W_*)$. By the torsion formula, $A(Z,Y_*,W_*)-A(Y_*,Z,W_*)$ is determined by $T$ and $K^S$. A tensor skew in its last two slots and symmetric in its first two vanishes, since six alternating transpositions change its sign. Hence $K^A$, and therefore $K$, is determined by $T$ and $\nabla\gring$. Finally $K=0$ means $\nabla=\Dring$, i.e.\ $T=0$ and $\nabla\gring=0$.

(b) On $TM$, $(\nabla^H_Z-\Dring^H_Z)Y_*=\nabla_ZY_*-\Dring_ZY_*=K_ZY_*$. On $T^*M$ the induced connections satisfy $(\nabla_ZY^*)(W_*)=Z(Y^*(W_*))-Y^*(\nabla_ZW_*)$ \PartI{Eq.~(7.1)}. Subtracting the same identity for $\Dring$ gives $-Y^*(K_ZW_*)=-(K_Z^*Y^*)(W_*)$. Hence $\nabla^H_Z-\Dring^H_Z=K_Z\oplus(-K_Z^*)=j_*(K_Z)$ on $\HM$. This endomorphism lies in $\mathfrak{so}(\HM)$, because $\langle j_*(a)\mathbf x,\mathbf y\rangle+\langle\mathbf x,j_*(a)\mathbf y\rangle=-x^*(ay_*)+y^*(ax_*)-y^*(ax_*)+x^*(ay_*)=0$. Both $\nabla^H_Z$ and $\Dring^H_Z$ are derivations of the Clifford product \PartI{Lemma~7.2}. So their difference is a $C^\infty(M)$-linear derivation of $\Cl(\HM)$. A derivation is determined by its values on the generators $\HM$. It is therefore the derivation extending $j_*(K_Z)$, which by \PartI{Lemma~4.3} is $[X_{j_*(K_Z)},\cdot\,]$ with $X_{j_*(K_Z)}=\tfrac12K^k{}_l(Z)e_k\wedge\theta^l=\tfrac12\mathcal K_Z$. The map $TM\otimes T^*M\to\Ext^2\HM$, $Y_*\otimes\xi\mapsto Y_*\wedge\xi$, is frame-independent, so $\mathcal K_Z$ is well defined. By linearity, $\mathcal K_Z=\mathcal K^A_Z+\mathcal K^S_Z$ with $\mathcal K^{A,S}_Z=2X_{j_*(K^{A,S}_Z)}$. Lemma~\ref{lem:splitting}(c) then places $\mathcal K^A_Z$ in $\Ext^2H_+\oplus\Ext^2H_-$ and $\mathcal K^S_Z$ in $H_+\wedge H_-$.

(c) By (b), $\tfrac12[\mathcal K^A_Z,\cdot\,]$ is the derivation extending $j_*(K^A_Z)$. Since $K^A_Z$ is $\gring$-skew, Lemma~\ref{lem:splitting}(c) gives $j_*(K^A_Z)\gamma_\pm=\gamma_\pm K^A_Z$. In particular this derivation maps $H_\pm$ into $H_\pm$. By the Leibniz rule it maps products of elements of $H_\pm$ into $\Cl(H_\pm)$, so it preserves both subalgebra bundles. An endomorphism is $\gring$-skew if and only if it is $(-\gring)$-skew. Hence $K^A_Z$ extends to a derivation $\delta^\pm_Z$ of $\Cl(TM,\pm\gring)$. The derivations $\tfrac12[\mathcal K^A_Z,\cdot\,]\circ\hat\gamma_\pm$ and $\hat\gamma_\pm\circ\delta^\pm_Z$ agree on the generators $TM$. They therefore coincide on $\Cl(TM,\pm\gring)$, which is the claim. For the symmetric part, $j_*(a)(Y_*\oplus\gring^\flat Y_*)=aY_*\oplus(-\gring^\flat aY_*)$ when $a$ is $\gring$-symmetric. With \eqref{eq:Hpm} this gives $j_*(K^S_Z)\gamma_\pm=-\gamma_\mp K^S_Z$. Thus $[\mathcal K^S_Z,\cdot\,]=2j_*(K^S_Z)$ on $\HM$ maps $H_+$ to $H_-$ and $H_-$ to $H_+$.
\end{proof}

\begin{theorem}[Hyperbolic generalization of Proposition~287]\label{thm:RCW-relation}
\begin{equation}\label{eq:RCW-relation}
\dcon_H^{\pm}\Psi=\dslash_H^{\pm}\Psi+\tfrac12\sum_m(\theta^m)_\pm\big[\mathcal K^{A}_{e_m}+\mathcal K^{S}_{e_m},\Psi\big],\qquad
\dcon_H\Psi=\DiracH\Psi+\tfrac1{\sqrt2}\sum_m\theta^m\big[\mathcal K_{e_m},\Psi\big].
\end{equation}
The correction $\mathcal K^A$, which contains the whole torsion contribution in the Riemann--Cartan case, acts separately and in the same way on each factor $\Cl(TM,\pm\gring)$ of the mother algebra; the correction $\mathcal K^S$, determined by the non-metricity, mixes the two factors. In particular, $\dcon_H=\DiracH$ if and only if $\nabla=\Dring$.
\end{theorem}
\begin{proof}
By Lemma~\ref{lem:distortion}(b), $\nabla^H_Z\Psi=\Dring^H_Z\Psi+\tfrac12[\mathcal K_Z,\Psi]$ for every $Z$ and every $\Psi\in\sec\Cl(\HM)$. Inserting this into \eqref{eq:DHnabla} with $Z=e_m$, and using Definition~\ref{def:DH} and $\mathcal K=\mathcal K^A+\mathcal K^S$, we get
$$\textstyle\dcon_H^{\pm}\Psi=\sum_m(\theta^m)_\pm\Dring^H_{e_m}\Psi+\tfrac12\sum_m(\theta^m)_\pm[\mathcal K_{e_m},\Psi]=\dslash_H^{\pm}\Psi+\tfrac12\sum_m(\theta^m)_\pm\big[\mathcal K^A_{e_m}+\mathcal K^S_{e_m},\Psi\big].$$
The correction is frame-independent, because $\sum_m(\theta^m)_\pm\otimes\mathcal K_{e_m}$ is, as in Proposition~\ref{prop:welldef}(a). Adding the two halves and using $(\theta^m)_++(\theta^m)_-=\sqrt2\,\theta^m$ (Lemma~\ref{lem:splitting}(b)), the coefficient becomes $\tfrac12\sqrt2=\tfrac1{\sqrt2}$. This is the second formula in \eqref{eq:RCW-relation}. By Lemma~\ref{lem:distortion}(c), $\tfrac12[\mathcal K^A_Z,\cdot\,]$ preserves each $\Cl(H_\pm)\simeq\Cl(TM,\pm\gring)$ and acts on both as the derivation extending $K^A_Z$, while $[\mathcal K^S_Z,\cdot\,]$ exchanges $H_+$ and $H_-$. By Lemma~\ref{lem:distortion}(a), $\gring(K^S_ZY_*,W_*)=-\tfrac12(\nabla_Z\gring)(Y_*,W_*)$, so $\mathcal K^S$ is determined by the non-metricity. In the Riemann--Cartan case $K^S=0$, so $K=K^A$ is determined by $T$ alone, and the whole torsion contribution lies in $\mathcal K^A$.

For the last statement, $\nabla=\Dring$ gives $K=0$, hence $\mathcal K=0$ and $\dcon_H=\DiracH$. Conversely, take $\Psi=\fH Y_*$ with $Y_*\in\sec TM$. Since $\fH$ is parallel for both $\nabla^H$ and $\Dring^H$ \PartI{Proposition~7.4}, we have $[\mathcal K_Z,\fH]=0$. As $\tfrac12[\mathcal K_Z,\cdot\,]$ is the derivation extending $j_*(K_Z)$, it follows that $\tfrac12[\mathcal K_Z,\fH Y_*]=\fH\,K_ZY_*$. Hence, with $s(\theta^m)=\tfrac1{\sqrt2}\theta^m$ and $s(W_*)=\tfrac1{\sqrt2}W_*$,
$$\textstyle(\dcon_H-\DiracH)(\fH Y_*)=\sqrt2\sum_m\theta^m\,\fH\,K_{e_m}Y_*=2\sqrt2\,\Lambda\Big(\sum_m\theta^m\otimes K_{e_m}Y_*\Big).$$
Here $\sum_m\theta^m\otimes K_{e_m}Y_*\in\sec(T^*M\otimes TM)$ is the endomorphism $Z\mapsto K_ZY_*$. Since $\Lambda$ is injective (Theorem~\ref{thm:realization}(a)), the difference vanishes for all $Y_*$ if and only if $K=0$, i.e.\ if and only if $\nabla=\Dring$.
\end{proof}

\subsection{Realization on multiforms}

\begin{theorem}\label{thm:RCW-realization}
Let $\Lambda$ be as in Theorem~\ref{thm:realization}, and let $E=\Ext TM$ carry the connection induced by $\nabla$. Then $\nabla^H\Lambda=\Lambda(\nabla\otimes1+1\otimes\nabla)$ and
$$\dcon_H\Lambda=\Lambda\circ2\big(d^{E}-\Theta^\rho\wedge i_\rho\big),\qquad \dcon_H^{\pm}\Lambda=\Lambda\circ\sum_k\big(\theta^k\cdot_{\pm\gring}\big)\nabla_{e_k},$$
where $d^E$ is the exterior covariant derivative of $\nabla$ on $\Ext T^*M\otimes E$ and $\Theta^\rho\wedge i_\rho$ acts on the form factor.
\end{theorem}
\begin{proof}
For every linear connection, $\nabla^H$ is a derivation of the Clifford product, $\nabla^H\fH=0$, and $\nabla^H$ restricts to $\nabla$ on $\Ext TM$ and $\Ext T^*M$ \PartI{Proposition~7.4}. Since $s$ commutes with the degree-preserving operators $\nabla_Z$, we get $\nabla^H_Z\big(s(\alpha)\fH s(\lambda)\big)=s(\nabla_Z\alpha)\fH s(\lambda)+s(\alpha)\fH s(\nabla_Z\lambda)$, i.e.\ $\nabla^H\Lambda=\Lambda(\nabla\otimes1+1\otimes\nabla)$. By Theorem~\ref{thm:realization}(a), $\theta^k$ acts under $\Lambda$ as $\sqrt2\,\theta^k\wedge\otimes1$. Hence $\dcon_H\Lambda(\omega)=\sqrt2\sum_k\theta^k\Lambda(\nabla_{e_k}\omega)=2\Lambda\big(\sum_k\theta^k\wedge\nabla_{e_k}\omega\big)$. Likewise $(\theta^k)_\pm$ acts as $\theta^k\cdot_{\pm\gring}$ on the first factor, which gives the formula for $\dcon_H^\pm$; this step is purely algebraic and needs no compatibility of $\nabla$ with $\gring$. It remains to show $\sum_k\theta^k\wedge\nabla_{e_k}=d^E-\Theta^\rho\wedge i_\rho$. On $\alpha\otimes\lambda$, with $\alpha\in\Ext^rT^*M$, one has $\sum_k\theta^k\wedge\nabla_{e_k}(\alpha\otimes\lambda)=\big(\sum_k\theta^k\wedge\nabla_{e_k}\alpha\big)\otimes\lambda+(-1)^r\alpha\wedge\nabla\lambda$ and $d^E(\alpha\otimes\lambda)=d\alpha\otimes\lambda+(-1)^r\alpha\wedge\nabla\lambda$. So their difference acts on the form factor only, and it is an antiderivation of degree $1$ of $\Ext T^*M$. It vanishes on functions, since $\sum_k\theta^k e_k(f)=df$. On a $1$-form, $(\theta^k\wedge\nabla_{e_k}\alpha)(Z_1,Z_2)=(\nabla_{Z_1}\alpha)(Z_2)-(\nabla_{Z_2}\alpha)(Z_1)=d\alpha(Z_1,Z_2)-\alpha(T(Z_1,Z_2))$, and $\alpha(T(Z_1,Z_2))=(\Theta^\rho\wedge i_\rho\alpha)(Z_1,Z_2)$. Since $\Theta^\rho\wedge i_\rho$ is also an antiderivation of degree $1$, the two agree on all forms, as they agree on the local generators.
\end{proof}

\begin{corollary}[Realization on the canonical ideal]\label{cor:RCW-forms}
With $\Phi_0(\alpha)=s(\alpha)\fH$, and $\dcon$ the Dirac operator of $\nabla$ on $\Cl(M,\gring)$ (Definition~\ref{def:284}),
$$\dcon_H^{+}\Phi_0=\Phi_0\circ\dcon=\Phi_0\circ(\dcon\wedge+\dcon\lrcorner),\qquad \dcon_H^{-}\Phi_0=\Phi_0\circ(\dcon\wedge-\dcon\lrcorner),\qquad \dcon_H\Phi_0=\Phi_0\circ2\,\dcon\wedge,$$
so that, by \eqref{eq:287},
\begin{align*}
\dcon_H^{\pm}\Phi_0&=\Phi_0\circ\Big[\big(d-\Theta^\rho\wedge i_\rho\big)\pm\big(-\delta-(\Theta-\mathbf Q)^\rho\lrcorner j_\rho\big)\Big],\\
\dcon_H\Phi_0&=\Phi_0\circ2\big(d-\Theta^\rho\wedge i_\rho\big).
\end{align*}
The non-metricity enters the two halves with opposite signs and cancels in $\dcon_H$, which depends only on the torsion.
\end{corollary}
\begin{proof}
Since $\Ext^0TM=\mathbb R$, we have $\Phi_0(\alpha)=\Lambda(\alpha\otimes1)$. So $\Phi_0$ is the restriction of $\Lambda$ to $\Ext T^*M\otimes1$, and it is a global isomorphism onto $\Cl(\HM)\fH$ by Theorem~\ref{thm:realization}(a) and \eqref{eq:fock}. The connection induced by $\nabla$ on $\Ext^0TM$ is the ordinary derivative, so the constant section $1$ of $E$ is $\nabla$-parallel for every linear connection. By Theorem~\ref{thm:RCW-realization}, $\nabla^H_Z\Phi_0(\alpha)=\Lambda(\nabla_Z\alpha\otimes1)=\Phi_0(\nabla_Z\alpha)$. Hence $\dcon_H^\pm$ and $\dcon_H$ preserve $\Cl(\HM)\fH$ and act there on $\alpha$ only.

For the positive half, Theorem~\ref{thm:RCW-realization} gives $\dcon_H^{+}\Phi_0(\alpha)=\Phi_0\big(\sum_k\theta^k\cdot_{\gring}\nabla_{e_k}\alpha\big)$. Here $\theta^k\cdot_\gring$ is the Clifford product of $\Cl(M,\gring)$, so $\sum_k\theta^k\cdot_{\gring}\nabla_{e_k}\alpha=\theta^k\wedge\nabla_{e_k}\alpha+\theta^k\lrcorner\nabla_{e_k}\alpha$. By Definition~\ref{def:284}, this is $\dcon\wedge\alpha+\dcon\lrcorner\alpha=\dcon\alpha$. For the negative half, $\theta^k\cdot_{-\gring}=\theta^k\wedge-\theta^k\lrcorner$, since $(-\gring)^\sharp=-\gring^\sharp$. Hence $\dcon_H^{-}\Phi_0=\Phi_0\circ(\dcon\wedge-\dcon\lrcorner)$, which is $\dcon_{-\gring}$ by \eqref{eq:minus-g}. Adding the two halves, the contractions cancel and $\dcon_H\Phi_0=\Phi_0\circ2\,\dcon\wedge$. This agrees with the first formula of Theorem~\ref{thm:RCW-realization}. Indeed, $d^E(\alpha\otimes1)=d\alpha\otimes1$ because $1$ is parallel, and $\Theta^\rho\wedge i_\rho$ acts on the form factor; so $2(d^E-\Theta^\rho\wedge i_\rho)$ restricts to $2(d-\Theta^\rho\wedge i_\rho)=2\,\dcon\wedge$.

The explicit formulas follow from \eqref{eq:287} and Proposition~\ref{prop:278}. Since $\dslash\wedge=d$ and $\dslash\lrcorner=-\delta$, we get $\dcon\wedge=d-\Theta^\rho\wedge i_\rho$ and $\dcon\lrcorner=-\delta-(\Theta-\mathbf Q)^\rho\lrcorner j_\rho$. Inserting these into the formulas for $\dcon_H^\pm\Phi_0$ and $\dcon_H\Phi_0$ gives the displayed identities. Finally, the non-metricity $\mathbf Q$ appears only in $\dcon\lrcorner$. This term enters $\dcon_H^\pm$ with the sign $\pm$, so it cancels in $\dcon_H=\dcon_H^++\dcon_H^-$. Thus $\dcon_H\Phi_0$ depends only on the torsion.
\end{proof}

\begin{remark}[Particular cases]\label{rem:cases}\leavevmode\vspace*{-\baselineskip}
\begin{enumerate}[label=(\alph*),topsep=0pt]
\item \emph{Riemann--Cartan} ($\nabla\gring=0$, $T\neq0$): $\mathcal K^S=0$; the corrections in \eqref{eq:RCW-relation} preserve each factor $\Cl(TM,\pm\gring)$, $\nabla^H$ preserves $H_\pm$, and $\dcon_H^{\pm}$ are Dirac operators of the Clifford modules of Proposition~\ref{prop:symbol}(b) with the Clifford connection $\nabla^H$. On the canonical ideal, $\dcon_H^{\pm}\leftrightarrow(d-\Theta^\rho\wedge i_\rho)\pm(-\delta-\Theta^\rho\lrcorner j_\rho)$.
\item \emph{Weyl} ($T=0$, $\nabla\gring\neq0$): $\dcon_H\Phi_0=\Phi_0\circ2d=\DiracH\Phi_0$, while $\dcon_H^{\pm}\leftrightarrow d\pm(-\delta+\mathbf Q^\rho\lrcorner j_\rho)$: the non-metricity correction appears with opposite signs in the two halves.
\end{enumerate}
Both cases follow from Lemmas~\ref{lem:splitting}(d) and~\ref{lem:distortion}, Proposition~\ref{prop:symbol}(b) and Corollary~\ref{cor:RCW-forms}, with $\mathbf Q=0$ in (a) and $\Theta=0$ in (b).
\end{remark}

\subsection{Poincar\'e duality and the square for arbitrary connections}

\begin{theorem}[Hyperbolic Poincar\'e duality with torsion and non-metricity]\label{thm:duality-RCW}
For every linear connection $\nabla$ on $M$ and $\Psi\in\sec\Ext^r\HM$,
$$\dcon_H\lrcorner\,\star_H\Psi=(-1)^r\star_H(\dcon_H\wedge\Psi),\qquad \dcon_H\wedge\star_H\Psi=(-1)^{r-1}\star_H(\dcon_H\lrcorner\Psi),$$
with no correction terms, and the same holds for $\dcon_H^{\pm}$.
\end{theorem}
\begin{proof}
The proof of Theorem~\ref{thm:duality} uses only the four facts (i)--(iv) listed there. We check that each of them holds for $\nabla^H$. (i) By \PartI{Lemma~7.2}, $\nabla^H$ is compatible with $\langle\,,\,\rangle$ for every linear connection $\nabla$: its connection matrix $j_*(\omega(Z))$ in a Witt-induced frame lies in $\mathfrak{so}(\HV)$ (cf.\ the proof of Lemma~\ref{lem:distortion}(b)). Hence, locally, $\nabla^H_Z=Z(\cdot)+[X_{j_*(\omega(Z))},\cdot\,]$, which preserves the grade of $\Ext\HM$ and commutes with reversion. (ii) $\varpi$ is $\nabla^H$-parallel \PartI{Proposition~7.4(c)}. (iii) and (iv) are fibrewise algebraic identities and do not involve the connection. Now let $\Psi\in\sec\Ext^r\HM$. By (i), (ii) and the Leibniz rule, $\nabla^H_Z(\tilde\Psi\varpi)=\widetilde{\nabla^H_Z\Psi}\,\varpi$, with $\nabla^H_Z\Psi\in\sec\Ext^r\HM$. By (iii) and (iv),
$$\theta^k\lrcorner\nabla^H_{e_k}(\tilde\Psi\varpi)=(-1)^r\,\widetilde{\theta^k\wedge\nabla^H_{e_k}\Psi}\;\varpi,\qquad \theta^k\wedge\nabla^H_{e_k}(\tilde\Psi\varpi)=(-1)^{r-1}\,\widetilde{\theta^k\lrcorner\nabla^H_{e_k}\Psi}\;\varpi .$$
Summing over $k$ and multiplying by $\sqrt2$ gives the two identities. For $\dcon_H^\pm$ we replace $\theta^k$ by $(\theta^k)_\pm\in\sec\HM$, since (iii) and (iv) hold for any vector. The coefficients $\theta^k$ and $(\theta^k)_\pm$ are never differentiated. Thus no correction term arises, although $\nabla^H$ does not preserve $H_\pm$ when $\nabla\gring\neq0$. For the same reason the torsion of $\nabla$ does not enter.
\end{proof}

\begin{remark}
Theorem~\ref{thm:duality-RCW} should be compared with \eqref{eq:285}, where the non-metricity $\mathbf Q$ produces correction terms. The difference is that the classical Hodge star $\star$ is built from the volume form of $\gring$, which is not $\nabla$-parallel when $\nabla\gring\neq0$, whereas the hyperbolic Poincar\'e operator $\star_H$ is built from $\varpi$, which is $\nabla^H$-parallel for every linear connection: the non-metricity is invisible to the hyperbolic structure, in accordance with \PartI{Remark~7.3}.
\end{remark}

\begin{theorem}[Square of $\dcon_H$]\label{thm:square-general}
Let $\Theta^m=\tfrac12T^m{}_{kl}\theta^k\wedge\theta^l$ and $\underline\Omega(Z_1,Z_2)=R^m{}_n(Z_1,Z_2)\,e_m\wedge\theta^n$, $R$ the curvature of $\nabla$. Then
\begin{equation}\label{eq:square-general}
(\dcon_H)^2\Psi=\tfrac12\sum_{k,l}\theta^k\theta^l\,\big[\underline\Omega(e_k,e_l),\Psi\big]-2\,\Theta^m\,\nabla^H_{e_m}\Psi .
\end{equation}
If $\nabla$ is torsion-free, $(\dcon_H)^2$ is of order zero and corresponds under $\Lambda$ to $4R^E\wedge$.
\end{theorem}
\begin{proof}
Write $\partial^\pi=\sum_k\theta^k\nabla^H_{e_k}$, so that $(\dcon_H)^2=2(\partial^\pi)^2$ by \eqref{eq:DHnabla}. Let $\nabla_Ze_l=\omega_l{}^m(Z)e_m$. Since $\nabla^H$ restricts to $\nabla$ on $T^*M$ \PartI{Proposition~7.4}, $\nabla^H_{e_k}\theta^l=-\omega_m{}^l(e_k)\theta^m$. As $\nabla^H$ is a derivation of the Clifford product \PartI{Lemma~7.2},
$$(\partial^\pi)^2\Psi=\theta^k(\nabla^H_{e_k}\theta^l)\nabla^H_{e_l}\Psi+\theta^k\theta^l\nabla^H_{e_k}\nabla^H_{e_l}\Psi=-\theta^k\theta^m\omega_m{}^l(e_k)\nabla^H_{e_l}\Psi+\theta^k\theta^l\nabla^H_{e_k}\nabla^H_{e_l}\Psi.$$
Since $\theta^k\theta^l=-\theta^l\theta^k$ for \emph{all} $k,l$ (isotropy of $T^*M$, \eqref{eq:witt}), only the antisymmetric part of $\nabla^H_{e_k}\nabla^H_{e_l}$ contributes.\footnote{Write $\nabla^H_{e_k}\nabla^H_{e_l}=S_{kl}+N_{kl}$, with $S_{kl}=\tfrac12(\nabla^H_{e_k}\nabla^H_{e_l}+\nabla^H_{e_l}\nabla^H_{e_k})=S_{lk}$ and $N_{kl}=\tfrac12[\nabla^H_{e_k},\nabla^H_{e_l}]=-N_{lk}$. Put $X=\sum_{k,l}\theta^k\theta^lS_{kl}$. Renaming the dummy indices $k\leftrightarrow l$ gives $X=\sum_{k,l}\theta^l\theta^kS_{lk}$. Since $\theta^l\theta^k=-\theta^k\theta^l$ and $S_{lk}=S_{kl}$, this is $-X$, so $X=0$. No commutation of $\theta^k$ with the operators is needed, as the coefficients always stand on the left. In $\Cl(M,\gring)$, instead, $\theta^a\theta^b=\theta^a\wedge\theta^b+\gring^{ab}$, and the symmetric part survives as the Laplace-type term $\gring^{ab}\nabla_{e_a}\nabla_{e_b}$.} So the second term equals $\tfrac12\theta^k\theta^l[\nabla^H_{e_k},\nabla^H_{e_l}]=\tfrac12\theta^k\theta^l\big(R^{\Cl}(e_k,e_l)+\nabla^H_{[e_k,e_l]}\big)$, where $R^{\Cl}$ is the curvature of $\nabla^H$ on $\Cl(\HM)$. The definition of the torsion, $T(e_k,e_l)=\nabla_{e_k}e_l-\nabla_{e_l}e_k-[e_k,e_l]$, gives
$$[e_k,e_l]=\big(\omega_l{}^m(e_k)-\omega_k{}^m(e_l)-T^m{}_{kl}\big)e_m .$$
We insert this into $\tfrac12\theta^k\theta^l\nabla^H_{[e_k,e_l]}$. In the term with $-\omega_k{}^m(e_l)$ we rename $k\leftrightarrow l$ and use $\theta^l\theta^k=-\theta^k\theta^l$. This gives $-\tfrac12\theta^l\theta^k\omega_l{}^m(e_k)=\tfrac12\theta^k\theta^l\omega_l{}^m(e_k)$, so the two $\omega$-terms are equal. Moreover $\theta^k\theta^l=\theta^k\wedge\theta^l$ in $\Ext T^*M$, so $\tfrac12T^m{}_{kl}\theta^k\theta^l=\Theta^m$. Hence
$$\tfrac12\theta^k\theta^l\nabla^H_{[e_k,e_l]}=\theta^k\theta^l\omega_l{}^m(e_k)\nabla^H_{e_m}-\Theta^m\nabla^H_{e_m}.$$
Now consider the first term of $(\partial^\pi)^2\Psi$, which comes from differentiating the coefficients $\theta^l$. Renaming the dummy indices $m\to l$ and $l\to m$, it reads $-\theta^k\theta^l\omega_l{}^m(e_k)\nabla^H_{e_m}\Psi$. This is the opposite of the first part of the last display, so the two cancel. Geometrically, put $\omega^m{}_l:=\omega_l{}^m(e_k)\theta^k$. By the first structure equation $d\theta^m=-\omega^m{}_l\wedge\theta^l+\Theta^m$, the first term of $(\partial^\pi)^2$ is $(d\theta^m-\Theta^m)\nabla^H_{e_m}$. On the other hand, $d\theta^m(e_k,e_l)=-\theta^m([e_k,e_l])$ gives $\tfrac12\theta^k\theta^l\nabla^H_{[e_k,e_l]}=-d\theta^m\,\nabla^H_{e_m}$. The terms with $d\theta^m$ cancel, and only the torsion survives. Therefore $(\partial^\pi)^2=\tfrac12\theta^k\theta^l R^{\Cl}(e_k,e_l)-\Theta^m\nabla^H_{e_m}$. It remains to identify $R^{\Cl}$. On $\HM=TM\oplus T^*M$, $\nabla^H$ is the direct sum of the connections induced by $\nabla$. Its curvature is therefore $R(Z_1,Z_2)\oplus\big(-R(Z_1,Z_2)^*\big)=j_*(R(Z_1,Z_2))$. The commutator of two derivations is a derivation, so $R^{\Cl}(Z_1,Z_2)$ is a $C^\infty(M)$-linear derivation of $\Cl(\HM)$. It is determined by its values on the generators $\HM$. Hence it is the derivation extending $j_*(R(Z_1,Z_2))$, which by \PartI{Lemma~4.3} is $[X_{j_*(R(Z_1,Z_2))},\cdot\,]=\tfrac12[\underline\Omega(Z_1,Z_2),\cdot\,]$. Multiplying $(\partial^\pi)^2$ by $2$ gives \eqref{eq:square-general}. If $T=0$, then $\Theta^m=0$ and no derivative of $\Psi$ remains, so $(\dcon_H)^2$ is of order zero. In this case Theorem~\ref{thm:RCW-realization} gives $\dcon_H\Lambda=\Lambda\circ2d^E$, hence $(\dcon_H)^2\Lambda=\Lambda\circ4(d^E)^2$. Finally, $(d^E)^2=R^E\wedge$ as in the proof of Theorem~\ref{thm:square-DH}(b): $d^2\alpha=0$, and the mixed terms $\pm\,d\alpha\wedge\nabla\lambda$ cancel.
\end{proof}

\begin{remark}[Comparison with the Riemann--Cartan case]\label{rem:compare-square}
Let $\nabla$ be a metric connection, so that $(M,\gring,\nabla)$ is a Riemann--Cartan space as in \cite{NotteCuelloRodriguesSouza2007}. There, the square of the Dirac operator $\dcon$ on $\Cl(M,\gring)$ splits as $\dcon^2=\dcon\cdot\dcon+\dcon\wedge\dcon$. The first part is a second-order operator of Laplace type \cite[Eq.~(35)]{NotteCuelloRodriguesSouza2007}. In $\Cl(\HM)$ the coefficients $\theta^k$ satisfy $\theta^k\theta^l=-\theta^l\theta^k$ for all $k,l$. Hence the analogue of $\dcon\cdot\dcon$ vanishes, and \eqref{eq:square-general} is the analogue of $\dcon\wedge\dcon$ alone. The torsion terms agree. For $f\in C^\infty(M)$, $[\underline\Omega,f]=0$ and \eqref{eq:square-general} gives $(\dcon_H)^2f=-2\,\Theta^m e_m(f)$. This is twice $\dcon\wedge\dcon f=-\Theta^\alpha e_\alpha(f)$ \cite[Eq.~(15)]{NotteCuelloRodriguesSouza2007}, the factor $2$ coming from $\dcon_H=\sqrt2\,\partial^\pi$. The full square of \cite{NotteCuelloRodriguesSouza2007} is recovered on the canonical ideal by the positive half. By Corollary~\ref{cor:RCW-forms}, $(\dcon_H^{+})^2\Phi_0=\Phi_0\circ\dcon^2$, which is the operator computed in \cite[Eqs.~(10), (39)]{NotteCuelloRodriguesSouza2007}. For $\nabla=\Dring$ this reduces to Theorem~\ref{thm:square-DH}(c).
\end{remark}

\section{The spinorial Dirac operator}\label{sec:spin}

We now turn to spinor fields. Unlike $\DiracH$ and $\dcon_H$, which act on the hyperbolic Clifford bundle $\Cl(\HM)$ through the derivation $\nabla^H$, the operator of this section acts on the spin-Clifford bundle $\Cl^l_{\SpineH}(M)$ and on the spinor bundles $S_H(M)$, $S_{c,H}(M)$, through the hyperbolic spin connection $\nabla^s$ of Part~I. It is the hyperbolic analogue of the spin-Dirac operator $D^s=e^a\nabla^s_{e_a}$ of Mosna and Rodrigues \cite[Definition~32]{MosnaRodrigues2004}. Throughout, $\nabla^H$ is the isotropic extension of a linear connection $\nabla$ on $M$ and $\nabla^s$ the associated hyperbolic spin connection \PartI{Definition~7.6}.

\subsection{Definition}

The term-by-term translation of $D^s$ is $E^A\nabla^s_{e_A}$, with $\{E_A\}$ a frame of $\HM$ and $\{E^A\}$ its reciprocal frame. Since $\nabla^s$ differentiates along vector fields, for the covector members of the frame this requires a map $\HM\to TM$; the only such map requiring no additional structure is the \emph{anchor} $\pi(Y_*\oplus Y^*)=Y_*$ of the standard Courant algebroid \cite[p.~633 and Theorem~2.3.4]{Courant1990}.

\begin{definition}[Hyperbolic spinorial Dirac operator]\label{def:spinDirac}
For any local frame $\{\underline E_A\}$ of $\HM$ with reciprocal frame $\{\underline E^A\}$,
$$\partial^s_H\Psi:=\sum_{A=1}^{2n}\underline E^A\cdot\nabla^s_{\pi(\underline E_A)}\Psi,\qquad \Psi\in\sec\Cl^l_{\SpineH}(M)$$
(or of its complexification, of $S_H(M)$ or of $S_{c,H}(M)$), where $\cdot$ is the module action of \PartI{Proposition~6.7}.\footnote{Here a vecfor $\mathbf Y=Y^A\sigma_A(\zeta)$, with $\{\sigma_A(\zeta)\}=\Upsilon(\zeta)$, is identified via \PartI{Proposition~6.6} with $[\zeta,Y^A\sigma_A]_{\mathrm{Ad}}$, $\sigma_A\in\HV$ the standard basis, so that $\mathbf Y\cdot[\zeta,\psi_\zeta]=[\zeta,Y^A\sigma_A\psi_\zeta]$; this is independent of $\zeta$, since $[\zeta u,u^{-1}au]_{\mathrm{Ad}}\cdot[\zeta u,u^{-1}\psi_\zeta]=[\zeta u,u^{-1}a\psi_\zeta]$. For $\Pcan$ and $\zeta=[e,1]$, $\theta^k\cdot[\zeta,\psi_\zeta]=[\zeta,\theta^k\psi_\zeta]$.}
\end{definition}

\begin{proposition}[Basic properties]\label{prop:spin-props}\leavevmode\vspace*{-\baselineskip}
\begin{enumerate}[label=(\alph*),topsep=0pt]
\item $\partial^s_H$ is independent of the frame and, for any local frame $\{e_k\}$ of $TM$,
$$\partial^s_H=\sum_k\theta^k\cdot\nabla^s_{e_k}=\tfrac1{\sqrt2}\sum_k(\sigma_k+\sigma_{n+k})\cdot\nabla^s_{e_k}.$$
\item $\partial^s_H(\Psi a)=(\partial^s_H\Psi)a$ for constant $a\in\CRH$; hence $\partial^s_H$ preserves every ideal subbundle $I_f(M)$ and maps $I^\pm_H(M)$ into $I^\mp_H(M)$.
\item $\partial^s_H(f\Psi)=df\cdot\Psi+f\,\partial^s_H\Psi$; the principal symbol is $\xi\mapsto\xi\,\cdot$, with $\xi\in T^*M$ isotropic, so $\sigma_{\partial^s_H}(\xi)^2=\langle\xi,\xi\rangle=0$.
\item \emph{(Dirac--Hestenes form.)} Write locally $\Psi=\psi\,\Xi_\zeta$ with $\psi\in\sec\Cl(H(U))$ \PartI{Corollary~6.8}, and put $\underline\omega_Z:=[\zeta,\omega^\zeta_Z]_{\mathrm{Ad}}$. Then
$$\nabla^s_Z\Psi=\big(\nabla^H_Z\psi+\tfrac12\,\psi\,\underline\omega_Z\big)\Xi_\zeta,\qquad \sqrt2\,\partial^s_H\Psi=\big(\dcon_H\psi+\tfrac1{\sqrt2}\,\theta^k\,\psi\,\underline\omega_{e_k}\big)\Xi_\zeta .$$
\end{enumerate}
\end{proposition}
\begin{proof}
(a) Let $\underline E'_A=M^B{}_A\underline E_B$ be another local frame. Since $\langle\underline E^A,\underline E_B\rangle=\delta^A_B$, its reciprocal frame is $\underline E'^A=(M^{-1})^A{}_B\underline E^B$. The anchor $\pi$ is a bundle map and $Z\mapsto\nabla^s_Z$ is $C^\infty(M)$-linear. Hence
$\sum_A\underline E'^A\cdot\nabla^s_{\pi(\underline E'_A)}=\sum_{A,B,C}(M^{-1})^A{}_BM^C{}_A\,\underline E^B\cdot\nabla^s_{\pi(\underline E_C)}=\sum_B\underline E^B\cdot\nabla^s_{\pi(\underline E_B)}$,
so $\partial^s_H$ is a global operator. For a frame $\{e_k\}$ of $TM$, take the Witt frame $\{e_k,\theta^k\}$. As $\langle\theta^k,e_l\rangle=\theta^k(e_l)=\delta^k_l$ and $e_k$, $\theta^k$ are isotropic, its reciprocal frame is $\{\theta^k,e_k\}$. Since $\pi(e_k)=e_k$ and $\pi(\theta^k)=0$, with $\nabla^s_0=0$, only the terms $\theta^k\cdot\nabla^s_{e_k}$ remain. Finally $\theta^k=\tfrac1{\sqrt2}(\sigma_k+\sigma_{n+k})$ by \eqref{eq:orthonormal}.

(b) By \PartI{Theorem~7.8(c)}, $\nabla^s_Z(\Psi a)=(\nabla^s_Z\Psi)a$ for constant $a\in\CRH$. The module action is on the left, so by associativity $\theta^k\cdot(\Psi a)=(\theta^k\cdot\Psi)a$. Hence $\partial^s_H(\Psi a)=(\partial^s_H\Psi)a$. If $\Psi=\Psi f$, then $\partial^s_H\Psi=\partial^s_H(\Psi f)=(\partial^s_H\Psi)f$, so $I_f(M)$ is preserved. For the chirality subbundles $I^\pm_H(M)=\{\Psi:\varpi\cdot\Psi=\pm\Psi\}$, note that $\nabla^s_Z(\varpi\cdot\Psi)=\varpi\cdot\nabla^s_Z\Psi$, since $\varpi$ is $\nabla^H$-parallel \PartI{Proposition~7.4}. Moreover $\varpi\theta^k=\hat\theta^k\varpi=-\theta^k\varpi$, because $\theta^k$ is odd. Thus $\varpi\cdot\partial^s_H\Psi=-\partial^s_H(\varpi\cdot\Psi)=\mp\partial^s_H\Psi$.

(c) $\nabla^s$ is a connection, so $\nabla^s_{e_k}(f\Psi)=e_k(f)\Psi+f\nabla^s_{e_k}\Psi$. Functions commute with the module action. By (a), $\partial^s_H(f\Psi)=\sum_ke_k(f)\,\theta^k\cdot\Psi+f\,\partial^s_H\Psi=df\cdot\Psi+f\,\partial^s_H\Psi$, since $df=\sum_ke_k(f)\theta^k$. Hence $\sigma_{\partial^s_H}(df)\Psi=\partial^s_H(f\Psi)-f\partial^s_H\Psi=df\cdot\Psi$. Every $\xi\in T^*_xM$ is $(df)_x$ for some $f$, so $\sigma_{\partial^s_H}(\xi)=\xi\,\cdot$. The module structure is associative \PartI{Proposition~6.7}, so $\xi\cdot(\xi\cdot\Psi)=\xi^2\cdot\Psi=\langle\xi,\xi\rangle\Psi$. Finally $\langle0\oplus\xi,0\oplus\xi\rangle=2\xi(0)=0$.

(d) Since $\Xi_\zeta=[\zeta,1]$ and $Z(1)=0$, the definition of $\nabla^s$ gives $\nabla^s_Z\Xi_\zeta=[\zeta,\tfrac12\omega^\zeta_Z]$. Under $\Cl(\HM)\simeq P_{\SpineH}(M)\times_{\mathrm{Ad}}\RH$, the module action is $[\zeta,a]_{\mathrm{Ad}}\cdot[\zeta,\psi_\zeta]=[\zeta,a\psi_\zeta]$. Hence $[\zeta,\tfrac12\omega^\zeta_Z]=\tfrac12\underline\omega_Z\cdot\Xi_\zeta$. The Leibniz rule \PartI{Theorem~7.8(b)} gives $\nabla^s_Z(\psi\,\Xi_\zeta)=(\nabla^H_Z\psi)\Xi_\zeta+\psi\,\nabla^s_Z\Xi_\zeta=\big(\nabla^H_Z\psi+\tfrac12\psi\,\underline\omega_Z\big)\Xi_\zeta$. Taking $Z=e_k$, multiplying on the left by $\theta^k$ and summing, (a) gives $\partial^s_H\Psi=\big(\sum_k\theta^k\nabla^H_{e_k}\psi+\tfrac12\theta^k\psi\,\underline\omega_{e_k}\big)\Xi_\zeta$. Multiplying by $\sqrt2$ and using $\dcon_H=\sqrt2\sum_k\theta^k\nabla^H_{e_k}$ \eqref{eq:DHnabla} gives the second formula, since $\sqrt2\cdot\tfrac12=\tfrac1{\sqrt2}$.
\end{proof}

Item (d) is the exact hyperbolic analogue of the relation between the spin-Dirac operator on $\Cl^l_{\Spine}(M,g)$ and the Dirac operator acting on Dirac--Hestenes spinor fields \cite[\S5]{MosnaRodrigues2004}: on the representative $\psi\in\sec\Cl(\HM)$, the spinorial operator is the Riemann--Cartan--Weyl hyperbolic Dirac operator of Section~\ref{sec:RCW} plus a connection term acting on the \emph{right}. The factor $\sqrt2$ reflects the normalization of Definition~\ref{def:DH}: $\sqrt2\,\partial^s_H$ is the spinorial counterpart of $\DiracH$.

\subsection{The square of $\partial^s_H$}

\begin{theorem}[Square of $\partial^s_H$]\label{thm:spin-square}
With $\Theta^m$ and $\underline\Omega$ as in Theorem~\ref{thm:square-general},
\begin{equation}\label{eq:spin-square}
(\partial^s_H)^2\Psi=\tfrac12\sum_{k,l}\theta^k\theta^l\,R^s(e_k,e_l)\Psi-\Theta^m\,\nabla^s_{e_m}\Psi=\tfrac14R^m{}_{nkl}\,\theta^k\theta^l\,(e_m\wedge\theta^n)\,\Psi-\Theta^m\,\nabla^s_{e_m}\Psi .
\end{equation}
If $\nabla$ is torsion-free, $(\partial^s_H)^2\Psi=\tfrac14R^m{}_{mkl}\,\theta^k\theta^l\,\Psi$, Clifford multiplication by the trace of the curvature. For the Levi-Civita connection of a metric of any signature, $(\partial^s_H)^2=0$ on all of $\Cl^l_{\SpineH}(M)$.
\end{theorem}
\begin{proof}
Let $\{e_k\}$ be a local frame of $TM$ with $\nabla_Ze_l=\omega_l{}^m(Z)e_m$. By Proposition~\ref{prop:spin-props}(a), $\partial^s_H=\sum_k\theta^k\cdot\nabla^s_{e_k}$. By the Leibniz rule \PartI{Theorem~7.8(b)} and $\nabla^H_{e_k}\theta^l=-\omega_m{}^l(e_k)\theta^m$,
$$(\partial^s_H)^2\Psi=-\theta^k\theta^m\omega_m{}^l(e_k)\,\nabla^s_{e_l}\Psi+\theta^k\theta^l\,\nabla^s_{e_k}\nabla^s_{e_l}\Psi .$$
Since $\theta^k\theta^l=-\theta^l\theta^k$ for all $k,l$ \eqref{eq:witt}, only the antisymmetric part of $\nabla^s_{e_k}\nabla^s_{e_l}$ contributes. The second term is therefore $\tfrac12\theta^k\theta^l\big(R^s(e_k,e_l)+\nabla^s_{[e_k,e_l]}\big)\Psi$. By the definition of the torsion, $[e_k,e_l]=\big(\omega_l{}^m(e_k)-\omega_k{}^m(e_l)-T^m{}_{kl}\big)e_m$. As in the proof of Theorem~\ref{thm:square-general}, this gives
$$\tfrac12\theta^k\theta^l\nabla^s_{[e_k,e_l]}=\theta^k\theta^l\omega_l{}^m(e_k)\nabla^s_{e_m}-\Theta^m\nabla^s_{e_m},$$
whose first part cancels the first term of $(\partial^s_H)^2$. This proves the first equality in \eqref{eq:spin-square}. Note the coefficients $\tfrac12$ and $-1$ instead of $\tfrac12\cdot2$ and $-2$, because there is no factor $\sqrt2$ in $\partial^s_H$. By \PartI{Theorem~7.8(h), Proposition~7.9}, $R^s(e_k,e_l)$ is left multiplication by $\tfrac12\underline\Omega(e_k,e_l)=\tfrac12R^m{}_{nkl}\,e_m\wedge\theta^n$. This gives the second equality.

Now let $T=0$, so $\Theta^m=0$. Applying \eqref{eq:witt} twice gives $\theta^k\theta^le_m=2\delta^l_m\theta^k-2\delta^k_m\theta^l+e_m\theta^k\theta^l$. Also $e_m\wedge\theta^n=e_m\theta^n-\delta^n_m$, because $\langle e_m,\theta^n\rangle=\delta^n_m$. The two $\delta$-terms are equal after renaming $k\leftrightarrow l$ and using the antisymmetry of $R^m{}_{nkl}$ in $(k,l)$. Hence
$$R^m{}_{nkl}\theta^k\theta^l(e_m\wedge\theta^n)=4R^m{}_{nkm}\theta^k\theta^n+e_mR^m{}_{nkl}\theta^k\theta^l\theta^n-R^m{}_{mkl}\theta^k\theta^l.$$
The middle term vanishes, because $\theta^k\theta^l\theta^n$ is totally antisymmetric and $R^m{}_{[nkl]}=0$ by the first Bianchi identity. The same identity gives $R^m{}_{mkl}=\mathrm{Ric}_{kl}-\mathrm{Ric}_{lk}$, with $\mathrm{Ric}_{nk}=R^m{}_{nmk}$. Therefore $4R^m{}_{nkm}\theta^k\theta^n=-4\,\mathrm{Ric}_{nk}\theta^k\theta^n=-2(\mathrm{Ric}_{nk}-\mathrm{Ric}_{kn})\theta^k\theta^n=2R^m{}_{mkl}\theta^k\theta^l$. The sum is $R^m{}_{mkl}\theta^k\theta^l$, and multiplying by $\tfrac14$ gives the stated formula. Finally, for the Levi-Civita connection of $\gring$, $R_{pmkl}=-R_{mpkl}$, so $R^m{}_{mkl}=\gring^{mp}R_{pmkl}=0$ and $(\partial^s_H)^2=0$.
\end{proof}

Comparing with Theorem~\ref{thm:square-general}: on $\Cl(\HM)$ the curvature acts by the commutator $[\underline\Omega,\cdot\,]$, on spinors by left multiplication, and only its trace survives.

\begin{remark}[Comparison with the generalized Lichnerowicz formula]\label{rem:lichnerowicz}
For a metric connection with torsion, the spin-Dirac operator of \cite{NotteCuelloRodriguesSouza2007} satisfies a generalized Lichnerowicz formula \cite[Eq.~(71)]{NotteCuelloRodriguesSouza2007}. Its square is the sum of a second-order Laplace-type term, the scalar term $\tfrac14R$, a term $\mathbf J$ produced by the torsion in the curvature, and $-\Theta^c\nabla^s_{e_c}$. Theorem~\ref{thm:spin-square} differs in two points. First, the Laplace-type term is absent, again because $T^*M$ is totally isotropic. Second, the scalar curvature does not appear. In the torsion-free case only the trace $\tfrac14R^m{}_{mkl}\theta^k\theta^l$ survives, and it vanishes for the Levi-Civita connection. Thus the term $\tfrac14R$ has no hyperbolic counterpart. With torsion, the role of $\mathbf J$ is played by the full curvature of $\nabla$ in \eqref{eq:spin-square}. The torsion term $-\Theta^m\nabla^s_{e_m}$ is the same in both formulas.
\end{remark}

\subsection{Decomposition into two Dirac-type operators}

\begin{theorem}[Decomposition of $\partial^s_H$]\label{thm:spin-decomp}
Let $\gring$ be a metric on $M$, $H_\pm$ and $\xi_\pm$ as in Section~\ref{sec:splitting}, $\pi_\pm(Y_*\oplus Y^*):=\tfrac12(Y_*\pm\gring^\sharp Y^*)$ (so $\pi=\pi_++\pi_-$), and
$$\partial^{s,\pm}_H\Psi:=\sum_A\underline E^A\cdot\nabla^s_{\pi_\pm(\underline E_A)}\Psi,\qquad \partial^s_{\pm\gring}:=\sqrt2\,\partial^{s,\pm}_H .$$
\begin{enumerate}[label=(\alph*)]
\item $\partial^s_H=\partial^{s,+}_H+\partial^{s,-}_H$ and, for any local frame of $TM$, $\partial^s_{\pm\gring}=\sum_k(\theta^k)_\pm\cdot\nabla^s_{e_k}$.
\item The principal symbols are $\sigma_{\partial^s_{\pm\gring}}(\xi)=\xi_\pm$, with $\xi_\pm^2=\pm|\xi|^2_\gring$ and $\xi_+\xi_-+\xi_-\xi_+=0$.
\item If $\nabla$ is $\gring$-compatible, $\partial^s_{\pm\gring}$ is the Dirac operator of the Clifford module $\Cl^l_{\SpineH}(M)$ over $\Cl(TM,\pm\gring)\simeq\Cl(H_\pm)$ with the compatible connection $\nabla^s$, and
$$\partial^s_H=\tfrac1{\sqrt2}\big(\partial^s_{\gring}+\partial^s_{-\gring}\big),$$
the spinorial counterpart of $\DiracH=\dslash_H^++\dslash_H^-$ (Definition~\ref{def:DH}).
\item In the Dirac--Hestenes form of Proposition~\ref{prop:spin-props}(d),
$$\partial^s_{\pm\gring}(\psi\,\Xi_\zeta)=\big(\dcon_H^{\pm}\psi+\tfrac12(\theta^k)_\pm\,\psi\,\underline\omega_{e_k}\big)\Xi_\zeta .$$
\end{enumerate}
\end{theorem}
\begin{proof}
(a) Since $\pi_+(\mathbf Y)+\pi_-(\mathbf Y)=Y_*=\pi(\mathbf Y)$ and $Z\mapsto\nabla^s_Z$ is $C^\infty(M)$-linear, $\nabla^s_{\pi(\underline E_A)}=\nabla^s_{\pi_+(\underline E_A)}+\nabla^s_{\pi_-(\underline E_A)}$. Summing over $A$ gives $\partial^s_H=\partial^{s,+}_H+\partial^{s,-}_H$. The maps $\pi_\pm$ are bundle maps, so the argument of Proposition~\ref{prop:spin-props}(a) shows that $\partial^{s,\pm}_H$ do not depend on the frame. We may therefore compute in the Witt frame $\{e_k,\theta^k\}$, whose reciprocal frame is $\{\theta^k,e_k\}$. Here $\pi_\pm(e_k)=\tfrac12e_k$ and $\pi_\pm(\theta^k)=\pm\tfrac12\gring^\sharp\theta^k=\pm\tfrac12\gring^{kl}e_l$. Hence
$$\partial^{s,\pm}_H=\tfrac12\sum_k\theta^k\cdot\nabla^s_{e_k}\pm\tfrac12\sum_{k,l}\gring^{kl}e_k\cdot\nabla^s_{e_l}=\tfrac12\sum_l\big(\theta^l\pm\gring^\sharp\theta^l\big)\cdot\nabla^s_{e_l},$$
where we used the symmetry of $\gring^{kl}$ and $\gring^\sharp\theta^l=\gring^{lk}e_k$. By \eqref{eq:Hpm}, $(\theta^l)_\pm=\tfrac1{\sqrt2}(\pm\gring^\sharp\theta^l\oplus\theta^l)$, so $\tfrac12(\theta^l\pm\gring^\sharp\theta^l)=\tfrac1{\sqrt2}(\theta^l)_\pm$. Multiplying by $\sqrt2$ gives $\partial^s_{\pm\gring}=\sum_k(\theta^k)_\pm\cdot\nabla^s_{e_k}$.

(b) Since $\nabla^s$ is a connection and functions commute with the module action, (a) gives
$\partial^s_{\pm\gring}(f\Psi)=\sum_ke_k(f)(\theta^k)_\pm\cdot\Psi+f\,\partial^s_{\pm\gring}\Psi=(df)_\pm\cdot\Psi+f\,\partial^s_{\pm\gring}\Psi$, by the linearity of $\xi\mapsto\xi_\pm$ and $df=\sum_ke_k(f)\theta^k$. As in Proposition~\ref{prop:symbol}(a), $\sigma_{\partial^s_{\pm\gring}}(\xi)=\xi_\pm$. The identities $\xi_\pm^2=\pm|\xi|^2_\gring$ and $\xi_+\xi_-+\xi_-\xi_+=0$ are Lemma~\ref{lem:splitting}(b).

(c) By Lemma~\ref{lem:splitting}(a), $\hat\gamma_\pm:\Cl(TM,\pm\gring)\to\Cl(H_\pm)\subset\Cl(\HM)$ are unital homomorphisms of algebra bundles. Combined with the module structure of \PartI{Proposition~6.7}, $u\cdot\Psi:=\hat\gamma_\pm(u)\cdot\Psi$ makes $\Cl^l_{\SpineH}(M)$ a Clifford module over $\Cl(TM,\pm\gring)$. If $\nabla\gring=0$, Lemma~\ref{lem:splitting}(d) gives $\nabla^H\gamma_\pm=\gamma_\pm\nabla$. With \PartI{Theorem~7.8(b)} this yields
$$\nabla^s_Z\big(\gamma_\pm(Y_*)\cdot\Psi\big)=\gamma_\pm(\nabla_ZY_*)\cdot\Psi+\gamma_\pm(Y_*)\cdot\nabla^s_Z\Psi,$$
so $\nabla^s$ is a Clifford connection for both module structures. The vectors $\gring^\sharp\theta^k$ form the $\gring$-reciprocal frame of $\{e_k\}$, and $\gamma_\pm$ maps them to $(\theta^k)_\pm$. Thus, by (a), $\partial^s_{\pm\gring}=\sum_k\gamma_\pm(\gring^\sharp\theta^k)\cdot\nabla^s_{e_k}$ is the Dirac operator of the corresponding module. For $-\gring$ the convention is the same as in Proposition~\ref{prop:symbol}(b): $\gring^\sharp$ is used for both factors, and $(-\gring)^\sharp$ would only change the overall sign. Finally, by (a), $\partial^s_H=\partial^{s,+}_H+\partial^{s,-}_H=\tfrac1{\sqrt2}(\partial^s_\gring+\partial^s_{-\gring})$. This identity holds for every linear connection. Compatibility with $\gring$ is needed only to interpret the halves as Dirac operators of Clifford modules.

(d) By Proposition~\ref{prop:spin-props}(d), $\nabla^s_{e_k}(\psi\,\Xi_\zeta)=\big(\nabla^H_{e_k}\psi+\tfrac12\psi\,\underline\omega_{e_k}\big)\Xi_\zeta$. The module action is associative \PartI{Proposition~6.7}. Multiplying on the left by $(\theta^k)_\pm$, summing over $k$ and using (a),
$$\partial^s_{\pm\gring}(\psi\,\Xi_\zeta)=\Big(\sum_k(\theta^k)_\pm\nabla^H_{e_k}\psi+\tfrac12(\theta^k)_\pm\,\psi\,\underline\omega_{e_k}\Big)\Xi_\zeta .$$
The first sum is $\dcon_H^{\pm}\psi$ by Definition~\ref{def:DHnabla}, which proves (d).
\end{proof}

\subsection{Hodge--de Rham realization on the canonical ideal}

\begin{theorem}\label{thm:spin-hodge}
Let $P=\Pcan$, $\gring$ a metric of any signature, $\nabla$ a $\gring$-compatible connection, and identify $\IH\simeq\Ext T^*M\simeq\Cl(M,\gring)$ by the Fock map \eqref{eq:Fock-map}. Then $\nabla^s$ corresponds to $\nabla$, $\xi_\pm$ acts as Clifford multiplication $\xi\,\cdot_{\pm\gring}$ in $\Cl(M,\pm\gring)$, and
$$\partial^s_{\gring}\longleftrightarrow\dcon=\dcon\wedge+\dcon\lrcorner,\qquad \partial^s_{-\gring}\longleftrightarrow\dcon\wedge-\dcon\lrcorner,\qquad \partial^s_H\longleftrightarrow\sqrt2\,\dcon\wedge,$$
with $\dcon\wedge=d-\Theta^\rho\wedge i_\rho$ by \eqref{eq:287}. For $\nabla=\Dring$:
$$\partial^s_{\gring}\leftrightarrow d-\delta=\dslash,\qquad \partial^s_{-\gring}\leftrightarrow d+\delta,\qquad \partial^s_H\leftrightarrow\sqrt2\,d,$$
so that $(\partial^s_{\pm\gring})^2\leftrightarrow\pm\Diamondop$, $\{\partial^s_{\gring},\partial^s_{-\gring}\}\leftrightarrow0$, and $(\partial^s_H)^2\leftrightarrow2d^2=0$, in agreement with Theorem~\ref{thm:spin-square}. The complex version holds verbatim on $\IcH\simeq\mathbb C\otimes\Ext T^*M$.
\end{theorem}
\begin{proof}
By \PartI{Theorem~6.13}, $\theta^k$ and $e_k$ act under $\Phi$ as $\sqrt2\,\theta^k\wedge$ and $\sqrt2\,i_{e_k}$, so $(\theta^k)_\pm=\tfrac1{\sqrt2}(\theta^k\pm\gring^\sharp\theta^k)$ acts as $\theta^k\wedge\pm i_{\gring^\sharp\theta^k}=\theta^k\cdot_{\pm\gring}$. By \PartI{Proposition~7.9}, $\nabla^s=\nabla\otimes1+1\otimes\nabla^{(1/2)}$, and the connection form $\tfrac12\operatorname{tr}\omega$ of $\nabla^{(1/2)}$ vanishes in positively oriented $\gring$-orthonormal frames \PartI{Proposition~7.4(d)}; hence $\nabla^s\leftrightarrow\nabla$. By Theorem~\ref{thm:spin-decomp}(a) and Definition~\ref{def:284},
$$\partial^s_{\pm\gring}\longleftrightarrow\textstyle\sum_k\theta^k\cdot_{\pm\gring}\nabla_{e_k}=\theta^k\wedge\nabla_{e_k}\pm\theta^k\lrcorner\nabla_{e_k}=\dcon\wedge\pm\dcon\lrcorner,$$
and $\partial^s_H=\tfrac1{\sqrt2}(\partial^s_\gring+\partial^s_{-\gring})\leftrightarrow\sqrt2\,\dcon\wedge$, with $\dcon\wedge=d-\Theta^\rho\wedge i_\rho$ by \eqref{eq:287}. For $\Dring$, Proposition~\ref{prop:278} gives $\dcon\wedge=d$, $\dcon\lrcorner=-\delta$; then $(d\mp\delta)^2=\pm\Diamondop$ by \eqref{eq:minus-g}, $\{d-\delta,d+\delta\}=2d^2-2\delta^2=0$ and $(\sqrt2\,d)^2=0$. Since $\IcH=\mathbb C\otimes\IH$ and $\nabla^s$ commutes with conjugation \PartI{Theorem~7.8(e)}, everything extends $\mathbb C$-linearly.
\end{proof}

Theorems~\ref{thm:spin-hodge} and Corollary~\ref{cor:hodge} show that, on the respective canonical ideals, the spinorial operators and the Clifford-bundle operators have the same Hodge--de Rham content: $\sqrt2\,\partial^s_H$ and $\DiracH$ both correspond to $2d$, and the halves to $d\mp\delta$. They differ outside the ideals and, for connections that are not metric, by the twist $(\Ext^nTM)^{1/2}$ of \PartI{Proposition~7.9}, which is absent for $\Cl(\HM)\fH$ because $\fH$ is parallel for every connection.

\section{The Dirac equation in \texorpdfstring{$\Cl^l_{\SpineH}(M)$}{Cl(M)}}\label{sec:equation}

By analogy with the Dirac equation in $\Cl^l_{\Spine}(M,g)$ (the $DEC\ell^l$) \cite[Eq.~(30)]{MosnaRodrigues2004},
$$D^s\psi\,\mathbf E^{21}-m\psi\,\mathbf E^0-qA\psi=0,$$
we consider, for a hyperbolic spin-Clifford field $\Psi$,
\begin{equation}\label{eq:H18}
\mathcal D_{J,K}\Psi:=\partial^s_H\Psi\,J-m\Psi K-q\mathcal A\Psi=0,
\end{equation}
where $\mathcal A\in\sec T^*M\subset\sec\Cl(\HM)$ is a potential acting by the module structure, $q$ a coupling constant, $m$ a mass parameter, and $J,K\in\CRH$ constants playing the roles of $\mathbf E^{21}$ and $\mathbf E^0$ (the term-by-term translation is $J=e_2e_1$, $K=e_0$).

\begin{proposition}[Covariance and Dirac--Hestenes form]\label{prop:covariance}
$\mathcal D_{J,K}$ is a well-defined first-order operator on $\Cl^l_{\SpineH}(M)$ (and on its complexification), independent of all choices of local sections. With $\Psi=\psi\,\Xi_\zeta$, $\mathcal D_{J,K}\Psi=0$ is equivalent to
$$\big(\partial^\pi_\nabla\psi+\tfrac12\theta^k\psi\,\underline\omega_{e_k}\big)\underline J-m\,\psi\,\underline K-q\mathcal A\psi=0,\qquad \partial^\pi_\nabla=\tfrac1{\sqrt2}\dcon_H,\quad \underline J:=[\zeta,J]_{\mathrm{Ad}},\ \underline K:=[\zeta,K]_{\mathrm{Ad}},$$
the hyperbolic analogue of the equivalence $DEC\ell^l\Leftrightarrow DHE$ of \cite[\S5]{MosnaRodrigues2004}.\footnote{$\underline J$ and $\underline K$ are the local sections of $\Cl(\HM)$ whose components in the spin frame $\zeta$ are the constants $J$ and $K$. They are neither constant nor global sections, since they depend on $\zeta$: under $\zeta\mapsto\zeta u$, $[\zeta u,J]_{\mathrm{Ad}}=[\zeta,uJu^{-1}]_{\mathrm{Ad}}$, which in general differs from $\underline J$, and likewise for $\underline K$. They coincide only when $J$ (resp.\ $K$) commutes with $\SpineH$, e.g.\ when it is a scalar. The same happens for the classical Dirac--Hestenes equation of Mosna and Rodrigues \cite[\S5]{MosnaRodrigues2004}: there the constants $\mathbf E^{21}$ and $\mathbf E^0$ become elements of the Clifford bundle determined by the chosen spin frame (the bivector $\gamma_2\gamma_1$ and the vector $\gamma_0$), so the Dirac--Hestenes equation depends on the spin frame, whereas the $DEC\ell^l$ does not. Proposition~\ref{prop:covariance} is the hyperbolic version of this equivalence.}
\end{proposition}
\begin{proof}
Right multiplication by a constant $a\in\CRH$ is well defined on $\Cl^l_{\SpineH}(M)$ \PartI{\S6.1}: $[\zeta,\psi_\zeta]a:=[\zeta,\psi_\zeta a]$ does not depend on $\zeta$, because $[\zeta u,u^{-1}\psi_\zeta]a=[\zeta u,(u^{-1}\psi_\zeta)a]=[\zeta u,u^{-1}(\psi_\zeta a)]=[\zeta,\psi_\zeta a]$, by the associativity of the Clifford product (left multiplication by $u^{-1}$ commutes with right multiplication by $a$). The term $\mathcal A\Psi$ is the module action of \PartI{Proposition~6.7}, which is independent of $\zeta$, and $\partial^s_H$ is a global operator (Proposition~\ref{prop:spin-props}(a)). Hence $\mathcal D_{J,K}$ is globally defined. To see that it is of first order, let $f\in C^\infty(M)$. The terms $m\Psi K$ and $q\mathcal A\Psi$ are $C^\infty(M)$-linear, since $(f\Psi)K=f(\Psi K)$ and $\mathcal A(f\Psi)=f\,\mathcal A\Psi$. By Proposition~\ref{prop:spin-props}(c) and the constancy of $J$, $\partial^s_H(f\Psi)\,J=f\,\partial^s_H\Psi\,J+(df\cdot\Psi)J$. Therefore
$$\mathcal D_{J,K}(f\Psi)-f\,\mathcal D_{J,K}\Psi=(df\cdot\Psi)\,J .$$
So the only derivative term is $\partial^s_H\Psi\,J$, and the principal symbol of $\mathcal D_{J,K}$ is $\xi\mapsto(\xi\cdot\Psi)J$, which is not identically zero for $J\neq0$ (otherwise $\RH\,T^*_xM\,\RH\,\underline J=0$, whereas the two-sided ideal generated by $T^*_xM$ is all of the simple algebra $\RH$). Thus $\mathcal D_{J,K}$ is a first-order operator. Its symbol is nilpotent, so, like $\partial^s_H$, it is not elliptic. Now let $\Psi=\psi\,\Xi_\zeta$. Since $\Xi_\zeta=[\zeta,1]$, we have $\Xi_\zeta J=[\zeta,J]=[\zeta,J]_{\mathrm{Ad}}\cdot[\zeta,1]=\underline J\,\Xi_\zeta$, and likewise $\Xi_\zeta K=\underline K\,\Xi_\zeta$. By Proposition~\ref{prop:spin-props}(d), $\partial^s_H\Psi=\big(\partial^\pi_\nabla\psi+\tfrac12\theta^k\psi\,\underline\omega_{e_k}\big)\Xi_\zeta$. Therefore
$$\mathcal D_{J,K}\Psi=\Big[\big(\partial^\pi_\nabla\psi+\tfrac12\theta^k\psi\,\underline\omega_{e_k}\big)\underline J-m\,\psi\,\underline K-q\mathcal A\psi\Big]\Xi_\zeta .$$
Since $\Xi_\zeta$ is invertible, $\mathcal D_{J,K}\Psi=0$ if and only if the bracket vanishes.
\end{proof}

\begin{proposition}[Restriction to ideals; absence of a real complex structure]\label{prop:H18-ideal}
Let $f$ be a primitive idempotent. If $fJ=fJf$ and $fK=fKf$, then $\mathcal D_{J,K}$ preserves $I_f(M)$ and, on it, $\Psi J=c_J\Psi$, $\Psi K=c_K\Psi$ with $fJf=c_Jf$, $fKf=c_Kf$, $c_J,c_K\in\mathbb R$ (resp.\ $\mathbb C$). In particular, no $J\in\RH$ acts on the real ideal spinor bundle $\IH$ as a complex structure, so $e_2e_1$ cannot play on $\IH$ the role that $\mathbf E^{21}$ plays on the real ideal of \cite{MosnaRodrigues2004}; on $\IcH$ that role is played by the scalar $i$. (If $e_1,e_2$ in the translation of \eqref{eq:H18} are Witt vectors, then $(e_2e_1)^2=0$; to obtain a square equal to $-1$ one must take, e.g., $J=\sigma_2\sigma_1$.)
\end{proposition}
\begin{proof}
Since $\RH\simeq M_{2^n}(\mathbb R)$ and $\CRH\simeq M_{2^n}(\mathbb C)$, for a primitive idempotent $f$ the algebra $f\RH f$ is $\mathbb R f$ (resp.\ $f(\CRH)f=\mathbb Cf$), so $fJf=c_Jf$ and $fKf=c_Kf$ with $c_J,c_K\in\mathbb R$ (resp.\ $\mathbb C$). Let $\Psi\in\sec I_f(M)$, so $\Psi=\Psi f$. Then $\Psi J=\Psi fJ=\Psi fJf=c_J\Psi$ and $\Psi K=c_K\Psi$. By Proposition~\ref{prop:spin-props}(b), $\partial^s_H\Psi\in\sec I_f(M)$, and $(\mathcal A\Psi)f=\mathcal A(\Psi f)=\mathcal A\Psi$ by associativity. Hence $\mathcal D_{J,K}\Psi=c_J\,\partial^s_H\Psi-mc_K\Psi-q\mathcal A\Psi\in\sec I_f(M)$. Now take $f=\fH$. If right multiplication by $J\in\RH$ preserves $\IH$, then $\fH J\in\IH$ fibrewise, i.e.\ $\fH J=\fH J\fH$. So $J$ acts on $\IH$ as the real scalar $c_J$, in agreement with the fact that the commutant of the real ideal is $\mathbb R$ \PartI{Proposition~3.5}. As $c_J^2\geq0$, it cannot square to $-1$. On $\IcH$ the scalar $i$ satisfies $\Psi i\in\IcH$ and $i^2=-1$. Finally, for Witt vectors $e_1^2=e_2^2=0$ and $e_1e_2=-e_2e_1$ by \eqref{eq:witt}, so $(e_2e_1)^2=-e_2^2e_1^2=0$; for orthonormal $\sigma_1,\sigma_2$, $(\sigma_2\sigma_1)^2=-\sigma_2^2\sigma_1^2=-1$.
\end{proof}

\begin{proposition}[A no-go result for the anchor operator]\label{prop:nogo}
Let $\nabla$ be torsion-free (e.g.\ $\nabla=\Dring$), $\mathcal A=0$, $m\neq0$ and $K$ invertible, $J$ arbitrary. Then every solution of $\mathcal D_{J,K}\Psi=0$ on $\Cl^l_{\SpineH}(M)$ (or its complexification) is $\Psi=0$.
\end{proposition}
\begin{proof}
Since $\nabla$ is torsion-free, Theorem~\ref{thm:spin-square} gives $(\partial^s_H)^2\Psi=\tfrac14R^m{}_{mkl}\theta^k\theta^l\Psi=\tfrac12\varrho\Psi$, where $\varrho:=\tfrac12R^m{}_{mkl}\,\theta^k\wedge\theta^l\in\sec\Ext^2T^*M$, because $\theta^k\theta^l=\theta^k\wedge\theta^l$ by \eqref{eq:witt}. For $\nabla=\Dring$, $\varrho=0$. With $\mathcal A=0$, the equation reads
$$\partial^s_H\Psi\,J=m\Psi K. \qquad(\ast)$$
Apply $\partial^s_H$ to both sides. Since $J,K$ are constant, Proposition~\ref{prop:spin-props}(b) gives $\tfrac12\varrho\Psi J=m(\partial^s_H\Psi)K$. As $m\neq0$ and $K$ is invertible, $\partial^s_H\Psi=\tfrac1{2m}\varrho\Psi JK^{-1}$. Inserting this into $(\ast)$ and multiplying on the right by $K^{-1}$ gives $\varrho\,\Psi L=2m^2\Psi$, with $L:=JK^{-1}JK^{-1}$. Left multiplication by $\varrho$ commutes with right multiplication by $L$ (associativity). By induction, $\varrho^N\Psi L^N=(2m^2)^N\Psi$ for every $N\geq1$: indeed $\varrho^{N+1}\Psi L^{N+1}=\varrho^N(\varrho\Psi L)L^N=2m^2\,\varrho^N\Psi L^N$. Finally, $\varrho^N\in\sec\Ext^{2N}T^*M$ vanishes for $2N>n$. Hence $(2m^2)^N\Psi=0$, and $\Psi=0$.
\end{proof}

\begin{proposition}[Dirac--K\"ahler realization with the positive half]\label{prop:DK}
Under the hypotheses of Theorem~\ref{thm:spin-hodge} with $\nabla=\Dring$, and with $\mathcal A_+:=\gamma_+(\gring^\sharp\mathcal A)\in\sec H_+$, the equation
$$\partial^s_{\gring}\Psi\,i-m\Psi-q\mathcal A_+\Psi=0,\qquad \Psi\in\sec\IcH,$$
is equivalent, under $\IcH\simeq\mathbb C\otimes\Ext T^*M$, to the Dirac--K\"ahler equation with minimal coupling, $i(d-\delta)\alpha-m\alpha-q\,\mathcal A\cdot_\gring\alpha=0$ \cite{Kahler1962,Graf1978}.
\end{proposition}
\begin{proof}
Each term of the equation preserves $\IcH$. Indeed, $\partial^s_\gring=\sum_k(\theta^k)_+\cdot\nabla^s_{e_k}$ (Theorem~\ref{thm:spin-decomp}(a)) commutes with right multiplication by constants, as in Proposition~\ref{prop:spin-props}(b); the scalar $i$ and the left action of $\mathcal A_+$ commute with right multiplication by $\fH$. Let $\Phi$ be the complex Fock map, $\Psi=\Phi(\alpha)$ with $\alpha\in\sec(\mathbb C\otimes\Ext T^*M)$. The factor $(\Ext^nTM)^{1/2}$ is trivialized by the volume form of $\gring$. By Theorem~\ref{thm:spin-hodge}, $\partial^s_\gring\Phi=\Phi\circ(d-\delta)$. As $\Phi$ is $\mathbb C$-linear, $(\partial^s_\gring\Psi)\,i=\Phi\big(i(d-\delta)\alpha\big)$ and $m\Psi=\Phi(m\alpha)$. Writing $\mathcal A=\sum_k\mathcal A_k\theta^k$, the linearity of $\xi\mapsto\xi_+$ gives $\mathcal A_+=\sum_k\mathcal A_k(\theta^k)_+$. Since $(\theta^k)_+$ acts as $\theta^k\cdot_\gring$ (Theorem~\ref{thm:spin-hodge}), $\mathcal A_+$ acts as $\mathcal A\cdot_\gring=\mathcal A\wedge+\mathcal A\lrcorner$. Thus the equation is $\Phi$ applied to $i(d-\delta)\alpha-m\alpha-q\,\mathcal A\cdot_\gring\alpha$, and $\Phi$ is an isomorphism.
\end{proof}

\begin{remark}[Scope]\label{rem:scope}
Propositions~\ref{prop:nogo} and~\ref{prop:DK} show that the \emph{literal} (anchor) reading of the spinorial Dirac operator yields in \eqref{eq:H18} an operator whose square has vanishing principal symbol and which, for torsion-free connections, admits no non-trivial massive solutions, whereas replacing $\partial^s_H$ by its positive half $\partial^s_\gring$ (Theorem~\ref{thm:spin-decomp}) turns \eqref{eq:H18}, on the complex canonical ideal, into the Dirac--K\"ahler equation. The same dichotomy holds for $\DiracH$ versus $\dslash_H^+$ on $\Cl(\HM)\fH$ (Corollary~\ref{cor:hodge}). The choice between the alternatives is a modelling decision that the formalism does not fix; what is established here is the mathematical content of each of them. As in \cite[Remark~33 and \S5]{MosnaRodrigues2004}, the distinction between the equation on $\Cl^l_{\SpineH}(M)$ and the corresponding Dirac--Hestenes equation on $\Cl(\HM)$ (Proposition~\ref{prop:covariance}) would be necessary to give physical content to \eqref{eq:H18}; no physical interpretation is claimed here.
\end{remark}

\section{Conclusions}\label{sec:conclusions}

Using the framework of Part~I \cite{PartI}, we have defined and studied the Dirac operators on the hyperbolic Clifford algebra $\RH=\Cl(\HV)$ in three stages.
\begin{enumerate}[label=(\roman*)]
\item The \emph{standard hyperbolic Dirac operator} $\DiracH=\dslash_H^++\dslash_H^-$ on $\Cl(\HM)$ (Section~\ref{sec:standard}) is the rigorous form of ``$\dslash_\gring\wtens1+1\wtens\dslash_{-\gring}$'': its halves are Dirac-type operators for $\gring$ and $-\gring$, built from the isotropic extension $\Dring^H$ and the metric splitting $\HM=H_+\oplus H_-$, while $\DiracH=\sqrt2\sum_k\theta^k\Dring^H_{e_k}$ does not depend on the splitting (Propositions~\ref{prop:welldef}--\ref{prop:symbol}). Through the isomorphism $\Cl(\HM)\simeq\Ext T^*M\otimes\Ext TM$ given by the canonical idempotent, $\DiracH$ is twice the exterior covariant derivative and $\dslash_H^\pm$ are twisted Dirac operators of $\Cl(M,\pm\gring)$; on the canonical ideal they reduce to $2d$ and $d\mp\delta$ (Theorem~\ref{thm:realization}, Corollary~\ref{cor:hodge}). Consequently $\DiracH^{\,2}$ is a zeroth-order curvature operator and the hyperbolic Laplacian $\Diamondop_H$ is the sum of two Laplace-type operators whose second-order parts cancel (Theorem~\ref{thm:square-DH}). A hyperbolic Poincar\'e duality holds (Theorem~\ref{thm:duality}).
\item Its generalization $\dcon_H$ to an arbitrary linear connection (Section~\ref{sec:RCW}) differs from $\DiracH$ by the distortion bivector $\mathcal K=\mathcal K^A+\mathcal K^S$: the part $\mathcal K^A$ acts separately and in the same way on each factor $\Cl(TM,\pm\gring)$ of the mother algebra, while $\mathcal K^S$, determined by the non-metricity, mixes them (Lemma~\ref{lem:distortion}, Theorem~\ref{thm:RCW-relation}). On multiforms the non-metricity enters the two halves with opposite signs and cancels in $\dcon_H$, which depends only on the torsion (Corollary~\ref{cor:RCW-forms}); and since $\varpi$ is parallel for every connection, the hyperbolic Poincar\'e duality holds without non-metricity corrections (Theorem~\ref{thm:duality-RCW}), in contrast with the classical identities \eqref{eq:285}.
\item The \emph{spinorial Dirac operator} $\partial^s_H$ (Section~\ref{sec:spin}), defined on the spin-Clifford bundle through the anchor of $TM\oplus T^*M$, decomposes as $\tfrac1{\sqrt2}(\partial^s_\gring+\partial^s_{-\gring})$, has square given by the trace of the curvature (zero for Levi-Civita), realizes $\sqrt2\,d$ and $d\mp\delta$ on the canonical ideal spinor bundle, and is related to $\dcon_H$ by a Dirac--Hestenes formula in which the spin connection acts on the right (Proposition~\ref{prop:spin-props}, Theorems~\ref{thm:spin-square}--\ref{thm:spin-hodge}).
\end{enumerate}
The associated Dirac equation is covariant; with the anchor operator it admits no massive solutions for torsion-free connections, whereas with the positive half it becomes the Dirac--K\"ahler equation (Section~\ref{sec:equation}). The physical interpretation of these alternatives, the Weitzenb\"ock formulas for $(\dslash_H^\pm)^2$ and $(\partial^s_{\pm\gring})^2$, and the extension to non-orientable manifolds through the full group $\mathrm{Spin}_H$ \PartI{Remark~5.4} are left for future work.

\section*{Declaration of generative AI and AI-assisted technologies in the manuscript preparation process}

During the preparation of this work, the authors used Claude (Anthropic) for improving the language and readability of the manuscript, checking the consistency of the notation and cross-references with Part~I, suggesting revised wording for some proofs, and assisting with the \LaTeX{} editing. After using this tool/service, the authors reviewed and edited the content as needed and took full responsibility for the content of the article.

\section*{Acknowledgments}

JMHS thanks CNPq (Grant No. 307641/2022-8) for financial support.

\end{document}